\pdfoutput=1
\documentclass[journal]{IEEEtran}

\usepackage[utf8]{inputenc}
\usepackage[T1]{fontenc}
\usepackage{amsmath,amssymb,amsfonts,amsthm}
\usepackage{mathtools}
\usepackage{booktabs}
\usepackage{graphicx}
\usepackage{xcolor}
\usepackage{tikz}
\usetikzlibrary{arrows.meta,calc}
\usepackage[numbers,sort&compress]{natbib}
\usepackage[nolist]{acronym}
\usepackage{algorithm}
\usepackage{algpseudocode}
\usepackage[hidelinks]{hyperref}

\DeclareMathOperator*{\argmin}{arg\,min}
\allowdisplaybreaks

\theoremstyle{plain}
\newtheorem{proposition}{Proposition}
\newtheorem{lemma}{Lemma}
\newtheorem{corollary}{Corollary}
\newtheorem{assumption}{Assumption}
\theoremstyle{remark}
\newtheorem{remark}{Remark}

\begin{document}
\bstctlcite{IEEEtac:BSTcontrol}
\begin{acronym}
    \acro{sdm}[SDM]{Sequential Decision Making}
   \acro{mdp}[MDP]{Markov Decision Process}
   \acro{rl}[RL]{reinforcement learning}
   \acro{sl}[SL]{Supervised Learning}
   \acro{ssl}[SSL]{Self-Supervised Learning}
   \acro{dp}[DP]{Dynamic Programming}
   \acro{adp}[ADP]{Approximate Dynamic Programming}
   \acro{sp}[SP]{Stochastic Programming}
   \acro{lp}[LP]{Linear Programming}
   \acro{mpc}[MPC]{model predictive control}
   \acro{empc}[EMPC]{Economic Model Predictive Control}
   \acro{td}[TD]{Temporal Difference}
   \acro{dpg}[DPG]{Deterministic Policy Gradient}
   \acro{spg}[SPG]{Stochastic Policy Gradient}
   \acro{mbrl}[MBRL]{Model-based Reinforcement Learning}
   \acro{dt}[DT]{Digital Twin}
   \acro{ml}[ML]{Machine Learning}
   \acro{lstm}[LSTM]{Long Short-Term Memory}
   \acro{rnn}[RNN]{Recurrent Neural Network }
   \acro{dnn}[DNN]{Deep Neural Network }
   \acro{dnns}[DNNs]{Deep Neural Networks}
   \acro{gp}[GP]{Gaussian process}
   \acro{ai}[AI]{Artificial Intelligence}
   \acro{mle}[MLE]{Maximum Likelihood Estimation}
   \acro{lqr}[LQR]{linear quadratic regulator}
   \acro{gpu}[GPU]{Graphics processing unit}
   \acro{tpu}[TPU]{Tensor processing unit}
   \acro{gans}[GANs]{Generative Adversarial Networks}
   \acro{cnns}[CNNs]{Convolutional Neural Networks}
   \acro{ls}[LS]{Least Squares}
   \acro{mse}[MSE]{Mean Squared Error}
    \acro{map}[MAP]{Maximum A Posteriori}
    \acro{gmm}[GMM]{Gaussian Mixture Model}
    \acro{hmm}[HMM]{Hidden Markov Model}
    \acro{elbo}[ELBO]{Evidence Lower Bound}
    \acro{vae}[VAE]{Variational Autoencoder}
    \acro{gan}[GAN]{Generative Adversarial Network}
    \acro{ode}[ODE]{Ordinary Differential Equations}
    \acro{ude}[UDE]{Universal Differential Equations} 
    \acro{ham}[HAM]{Hybrid Analysis and Modeling} 
    \acro{vi}[VI]{Variational Inference} 
    \acro{em}[EM]{Expectation-Maximization} 
    \acro{lstdq}[LSTDQ]{Least Square Temporal Difference Q-learning} 
    \acro{rldp}[RLDP]{Reinforcement Learning of Decision Processes}
    \acro{or}[OR]{Operations Research}
    \acro{mppi}[MPPI]{Model Predictive Path Integral}
    \acro{cem}[CEM]{Cross Entropy Method}
    \acro{ift}[IFT]{implicit function theorem}
    \acro{ppo}[PPO]{Proximal Policy Optimization}
    \acro{sac}[SAC]{Soft Actor Critic}
    \acro{llm}[LLM]{Large Language Model}
    \acro{nn}[NN]{Neural Network}
    \acro{rp}[RP]{Reparameterization Gradient}
    \acro{lr}[LR]{Likelihood-ratio Gradient}
    \acro{pd}[PD]{Pathwise Derivative}
     \acro{svg}[SVG]{Stochastic Value Gradients}
     \acro{ddpg}[DDPG]{Deep Deterministic Policy Gradient}
     \acro{td3}[TD3]{Twin Delayed Deep Deterministic Policy Gradient}
    \acro{shac}[SHAC]{Short-Horizon Actor-Critic}
    \acro{ad}[AD]{automatic differentiation}
    \acro{jvp}[JVP]{Jacobian-vector product}
    \acro{vjp}[VJP]{vector-Jacobian product}
    \acro{gmres}[GMRES]{Generalized Minimal Residual}
    \acro{bo}[BO]{Bayesian optimization}
    \acro{es}[ES]{Evolutionary Strategy}
    \acro{nlp}[NLP]{nonlinear program}
    \acro{ocp}[OCP]{Optimal Control Problem}
    \acro{kkt}[KKT]{Karush--Kuhn--Tucker}
    \acro{sqp}[SQP]{Sequential Quadratic Programming}
    \acro{rlmpc}[RL-MPC]{Reinforcement Learning-based Model Predictive Control}
    \acro{licq}[LICQ]{linear independence constraint qualification}
    \acro{sosc}[SOSC]{second-order sufficient conditions}
\end{acronym}

\begin{acronym}
  \acro{deepc}[DeePC]{Data-Enabled Predictive Control}
  \acro{pv}[PV]{photovoltaic}
  \acro{qp}[QP]{Quadratic Program}
  \acro{hp}[HP]{heat pump}
  \acro{soc}[SOC]{state of charge}
  \acro{cop}[COP]{coefficient of performance}
  \acro{crf}[CRF]{capital recovery factor}
  \acro{cmaes}[CMA-ES]{covariance matrix adaptation evolution strategy}
  \acro{tes}[TES]{thermal energy storage}
\end{acronym}

\title{Co-Designing Stochastic Systems with\\ Model Predictive Control in Closed Loop}

\author{Akhil~S.~Anand and Sebastien~Gros%
\thanks{This work was supported by the Research Council of Norway through the Norwegian Centre on AI for Decisions (\href{https://aid-centre.no}{aid-centre.no}) under Grant 357485.}%
\thanks{The authors are with the Department of Engineering Cybernetics, Norwegian University of Science and Technology (NTNU), 7491 Trondheim, Norway (e-mail: akhil.s.anand@ntnu.no; sebastien.gros@ntnu.no).}}

\markboth{}{}

\maketitle

\begin{abstract}
We consider the simulation-based co-design of a stochastic system and the model predictive controller (MPC) that operates it. The design variables of the system are optimized jointly with the parameters of the MPC. The main challenge is that the design affects the closed loop through the system dynamics and also through the MPC, which depends on the design implicitly through its prediction model and constraints. Existing derivative-free co-design methods scale poorly with the number of design variables, and gradient-based methods replace the MPC by an explicit MPC computed offline, embed all its instances in one large program, or are restricted to unconstrained controllers. We derive the exact co-design gradient and compute it by backpropagation through a differentiable stochastic simulator, the MPC and the construction of the MPC from the design, including a possible re-identification of the MPC prediction model from data of the updated system. We show that the contribution of the MPC to this gradient can be interpreted through the closed-loop shadow prices of the design-dependent constraints, and that classical sizing rules based on dual variables follow as a special case under perfect foresight. We provide a stochastic gradient co-design algorithm, show its convergence and evaluate it on sizing a residential energy system with Nordic electricity market and weather data.
\end{abstract}


\section{Introduction}\label{sec:intro}
\begin{figure*}[t]
\centering
\definecolor{decc}{RGB}{0,84,170}\definecolor{mpcc}{RGB}{38,120,62}\definecolor{sysc}{RGB}{190,98,22}
\definecolor{objc}{RGB}{88,72,128}\definecolor{gradc}{RGB}{176,0,32}
\begin{tikzpicture}[
  font=\footnotesize,
  >={Latex[length=1.9mm,width=1.6mm]},
  box/.style={draw=#1!80!black, fill=#1!10, rounded corners=2.5pt, line width=0.7pt, align=center, inner sep=3pt, minimum height=10mm},
  fwd/.style={->, line width=0.6pt, draw=black!80, rounded corners=3pt},
  bwd/.style={->, line width=0.6pt, dashed, draw=gradc, rounded corners=3pt},
  lab/.style={font=\scriptsize, inner sep=1.5pt, text=black!85},
  gtag/.style={font=\scriptsize, text=gradc, fill=gradc!7, rounded corners=1.5pt, inner sep=2pt, align=center},
  grp/.style={font=\scriptsize\itshape, text=#1!70!black},
]
\fill[decc!5, rounded corners=5pt] (-1.8,-1.475) rectangle (1.8,1.525);
\draw[decc!45, line width=0.5pt, rounded corners=5pt] (-1.8,-1.475) rectangle (1.8,1.525);
\fill[black!4, rounded corners=5pt] (7.55,-1.475) rectangle (11.45,1.525);
\draw[black!35, line width=0.5pt, rounded corners=5pt] (7.55,-1.475) rectangle (11.45,1.525);
\node[grp=decc, fill=white, inner sep=2pt] at (0,1.525) {optimized jointly};
\node[grp=black, fill=white, inner sep=2pt] at (9.5,1.525) {closed loop, $t=0,\ldots,T-1$};
\node[box=decc, minimum width=30mm] (nu) at (0,0.775) {{\color{decc!75!black}\textbf{tunable parameters}}\\[-1pt] $\nu\in\mathcal{T}$};
\node[box=decc, minimum width=30mm] (th) at (0,-0.775) {{\color{decc!75!black}\textbf{design}}\\[-1pt] $\theta\in\Theta$};
\node[box=mpcc, minimum width=30mm] (par) at (4.75,0.775) {{\color{mpcc!75!black}\textbf{MPC parameters}~\eqref{eq:model_map}}\\[-1pt] $\vartheta=(m(\theta),\nu)$};
\node[box=mpcc, minimum width=32mm] (mpc) at (9.5,0.775) {{\color{mpcc!75!black}\textbf{MPC policy}~\eqref{eq:policy}}\\[-1pt] $u_t=\pi(x_t;\vartheta)$};
\node[box=sysc, minimum width=32mm] (sys) at (9.5,-0.775) {{\color{sysc!75!black}\textbf{system}~\eqref{eq:plant}}\\[-1pt] $x_{t+1}=f_\theta(x_t,u_t,w_t)$};
\node[box=objc, minimum width=36mm, minimum height=30mm] (J) at (14.3,0.025) {{\color{objc!75!black}\textbf{co-design objective}~\eqref{eq:J}}\\[4pt] $J=\underbrace{\mathbb{E}_\omega\big[G(\vartheta,\theta,\omega)\big]}_{\text{OPEX}}+\underbrace{\rho(\theta)}_{\text{CAPEX}}$};
\draw[fwd] ([yshift=1.5mm]nu.east) -- node[lab,above] {$\nu$} ([yshift=1.5mm]par.west);
\draw[fwd] ([yshift=1.5mm]par.east) -- node[lab,above] {$\vartheta$} ([yshift=1.5mm]mpc.west);
\draw[fwd] ([yshift=1.5mm]mpc.east) -- node[lab,above,pos=0.6] {$u_t$} ([yshift=1.5mm]mpc.east -| J.west);
\draw[fwd] ([yshift=-1.2mm]th.east) -- node[lab,above,pos=0.74] {$\theta$} ([yshift=-1.2mm]sys.west);
\draw[fwd] ([yshift=1.5mm]sys.east) -- node[lab,above,pos=0.6] {$x_t$} ([yshift=1.5mm]sys.east -| J.west);
\draw[fwd] ([xshift=-9mm]sys.south |- 0,-1.68) -- node[lab,left,pos=0.2] {$w_t$} ([xshift=-9mm]sys.south);
\draw[fwd] ([yshift=3.6mm]th.east) -| node[lab,left,pos=0.8] {map $m$} ([xshift=-2.5mm]par.south);
\draw[fwd] ([xshift=-9mm]sys.north) -- node[lab,left] {$x_t$} ([xshift=-9mm]mpc.south);
\draw[fwd] ([xshift=9mm]mpc.south) -- node[lab,right] {$u_t$} ([xshift=9mm]sys.north);
\draw[bwd] ([xshift=-2mm]mpc.south) -- ([xshift=-2mm]sys.north);
\draw[bwd] ([xshift=2mm]sys.north) -- ([xshift=2mm]mpc.south);
\draw[bwd] ([yshift=-1.5mm]mpc.east -| J.west) -- node[lab,below,pos=0.4,text=gradc] {$\bar u_t$} ([yshift=-1.5mm]mpc.east);
\draw[bwd] ([yshift=-1.5mm]sys.east -| J.west) -- node[lab,below,pos=0.4,text=gradc] {$\bar x_t$} ([yshift=-1.5mm]sys.east);
\draw[bwd] ([yshift=-1.5mm]mpc.west) -- node[lab,below,text=gradc] {$\nabla_\vartheta J$} ([yshift=-1.5mm]par.east);
\draw[bwd] ([yshift=-1.5mm]par.west) -- node[gtag,below=1pt] {$\nabla_\nu J$~\eqref{eq:tunable_gradient}} ([yshift=-1.5mm]nu.east);
\draw[bwd] ([xshift=2.5mm]par.south) |- ([yshift=1.2mm]th.east);
\node[gtag, anchor=west] at ([xshift=4.5mm,yshift=-4.6mm]par.south) {policy effect\\[1.5pt] $M_\theta^\top\nabla_\vartheta J$~\eqref{eq:policy_effect}};
\draw[bwd] ([yshift=-3.6mm]sys.west) -- node[gtag,below=1pt,pos=0.33] {direct effect $\nabla_\theta J$~\eqref{eq:direct}} ([yshift=-3.6mm]th.east);
\draw[fwd] ([xshift=5mm]th.south) |- node[lab,above,pos=0.62] {$\theta$} (13.7,-1.93) -- (13.7,-1.475);
\draw[bwd,-] (13.2,-1.475) |- (7.3,-1.80) -- (7.3,-1.135);
\end{tikzpicture}
\caption{{Co-design framework. The design $\theta$ influences the closed loop directly and through the MPC parameters $m(\theta)$, and the tunable parameters $\nu$ through only the MPC. Solid arrows show the closed-loop simulation and dashed arrows the reverse-mode gradient, with the adjoints $\bar x_t$, $\bar u_t$ of~\eqref{eq:adjoints}.}}
\label{fig:method}
\end{figure*}
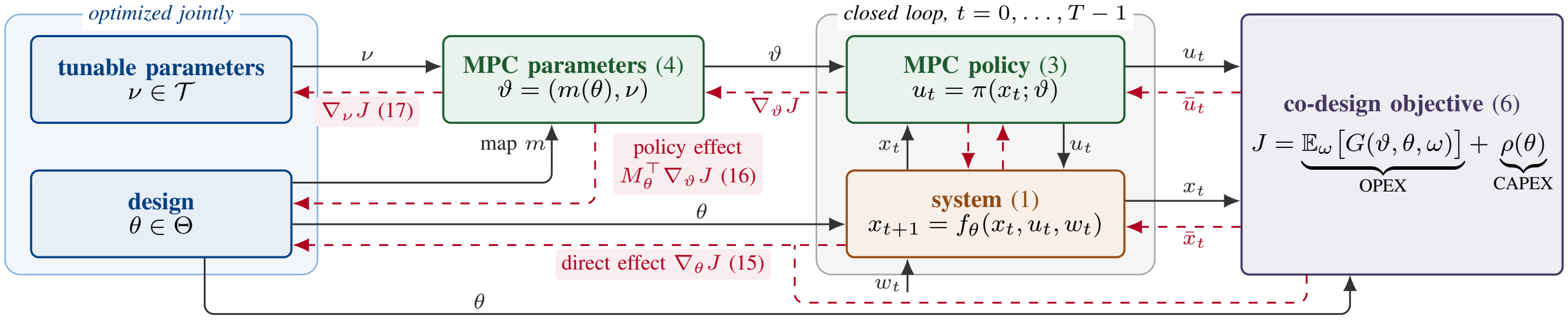

Co-design, also called control co-design~\citep{herber2017nested}, optimizes the design of a system together with the controller that operates it. The two are coupled because the design is evaluated by its closed-loop performance, which depends on the controller, and the controller in turn depends on the design. Optimizing the design must account for its effect on the controller~\citep{fathy2001coupling,herber2017nested}. For a model predictive controller (MPC)\acused{mpc}, this effect has two parts. The \ac{mpc} relies on a prediction model and on constraints that encode the design, such as a storage capacity or a converter rating. A design change alters the \ac{mpc} itself. The \ac{mpc} also has tunable parameters, such as the weights of its cost, whose optimal values depend on the design. These parameters should therefore be optimized jointly with the design.

Existing co-design methods with an \ac{mpc} treat the closed-loop response of the \ac{mpc} to the design only implicitly. Derivative-free methods treat the closed loop as a black box~\citep{falugi2025robust} and scale poorly with the design dimension. Another approach computes the \ac{mpc} offline as an explicit function of the state and the design, exactly for a linear model with linear constraints and a quadratic cost~\citep{diangelakis2017process}, or approximately~\citep{tsai2023control}, and optimizes the design with this function instead of the \ac{mpc}. The exact function is tractable only for small problems, since its complexity grows combinatorially with the number of constraints~\citep{bemporad2002explicit}. Bilevel formulations replace every \ac{mpc} instance by its \ac{kkt} conditions, embedded as complementarity constraints of one design program~\citep{palmaflores2022integration}, which grows with the number of time steps and disturbance scenarios. Such a program violates the Mangasarian--Fromovitz constraint qualification at every feasible point~\citep{fletcher2006local}, a condition on which standard solvers rely.

One class of co-design methods differentiates the solution of a single open-loop optimal control problem with respect to the design by implicit differentiation of its optimality conditions~\citep{ha2018computational,kotary2026learning}, which neglects the closed-loop effect of the design. Closed-loop design gradients have been obtained only under approximations, through an unconstrained \ac{lqr} formed from the linearization of the system~\citep{he2026adjoint} or through the dual variables of a convex approximation of the \ac{mpc}~\citep{ramadan2026envelope}. Similarly, Benders decomposition for storage sizing builds its cuts from the dual variables of receding-horizon subproblems with fixed initial states, and thus neglects the effect of the design on the later states~\citep{fortenbacher2018optimal}. None of them provides the exact co-design gradient for an \ac{mpc} in closed loop with a stochastic system.

In practice the prediction model of the \ac{mpc} approximates the system, typically without accounting for its stochasticity. It is obtained either by model-order reduction or by identification or learning from data of the system~\citep{hewing2020learning}. Such a model depends on the design, and the co-design gradient must account for this dependence. Under mild conditions, the solution of an \ac{mpc} is differentiable with respect to its parameters except where its active set changes~\citep{fiacco1983introduction}, and current solvers compute these sensitivities efficiently~\citep{andersson2018sensitivity,frey2025differentiable}. They are already used to tune an \ac{mpc} on a fixed system by backpropagation through the closed loop~\citep{agrawal2020learning,zuliani2025bpmpc} and in \ac{rl} over \ac{mpc}~\citep{gros2019data}.

We consider an \ac{mpc} solved by an interior-point method at a fixed barrier parameter~\citep{wills2004barrier}, so that the closed loop is differentiable in the design without tracking the active set. In this paper, we propose a simulation-based co-design method for such an \ac{mpc} operating in closed loop with a stochastic system, where the design of the system and the tunable parameters of the \ac{mpc} are optimized jointly. The contributions are the following:

\begin{itemize}
\item The stochastic co-design gradient, derived by sensitivity analysis of the closed loop, the \ac{mpc} and the construction of the \ac{mpc} from the design, including prediction models constructed from data (Sections~\ref{sec:problem} and~\ref{sec:gradient}).
\item A stochastic gradient co-design algorithm on closed-loop simulations and its convergence analysis (Section~\ref{sec:algorithm}).
\item An interpretation of the contribution of the \ac{mpc} to the co-design gradient through closed-loop shadow prices, and an optimality analysis of the method (Section~\ref{sec:shadow}).
\item A case study on sizing a residential energy system with Nordic electricity market and weather data (Section~\ref{sec:example}).
\end{itemize}

\section{Problem Formulation}\label{sec:problem}
This section introduces the parameterized stochastic system, the \ac{mpc} policy and its dependence on the design, the co-design problem, and the identification of the prediction model.
\subsection{System and MPC Policy}\label{sec:mpc_policy}
Consider the discrete-time stochastic system
\begin{equation}\label{eq:plant}
x_{t+1}=f_\theta(x_t,u_t,w_t),
\end{equation}
where $x_t\in\mathbb{R}^{n_x}$ is the state, $u_t\in\mathbb{R}^{n_u}$ is the control input and $w_t$ is a disturbance. The dynamics are parameterized by the vector of design variables $\theta\in\Theta\subset\mathbb{R}^{n_\theta}$, where $\Theta$ is a compact convex set. The system is controlled by an \ac{mpc}, which at time $t$ and state $x$ solves
\begin{equation}\label{eq:mpc}
\begin{aligned}
\min_{\hat x,\hat u}\;&\sum_{k=0}^{N-1}\ell_\vartheta(\hat x_k,\hat u_k)+\ell^N_\vartheta(\hat x_N)\\
\text{s.t.}\;&\hat x_0=x,\quad \hat x_{k+1}=\hat f_\vartheta(\hat x_k,\hat u_k),\quad k=0,\ldots,N-1,\\
&h^u_\vartheta(\hat x_k,\hat u_k)\le0,\quad k=0,\ldots,N-1,\\
&h^x_\vartheta(\hat x_k)\le0,\quad k=1,\ldots,N,
\end{aligned}
\end{equation}
with prediction horizon $N$, stage and terminal costs $\ell_\vartheta$ and $\ell^N_\vartheta$, prediction model $\hat f_\vartheta$, input and mixed constraints $h^u_\vartheta$, and state constraints $h^x_\vartheta$. The vector $\vartheta\in\mathbb{R}^{n_\vartheta}$ collects the parameters of the \ac{mpc} that are optimized in the co-design. The hat and the stage index $k$ distinguish predicted quantities from those of the system, which are indexed by $t$. The \ac{mpc} policy is the first input of the optimal sequence,
\begin{equation}\label{eq:policy}
u_t=\pi(x_t;\vartheta)\triangleq\hat u_0^\star(x_t,\vartheta).
\end{equation}
Data of~\eqref{eq:mpc} that depend on the realization of the disturbances, such as forecasts over the horizon, are counted as components of the state $x_t$~\citep{bertsekas2019reinforcement}, so that $\pi$ is a function of the state. The dependence of $\pi$ on $t$ through other time-varying data and through the horizon is left implicit.

The prediction model $\hat f_\vartheta$ is possibly a simplified model of $f_\theta$, and the constraints of the \ac{mpc} encode the physical limits of the designed system. We write the \ac{mpc} parameters as
\begin{equation}\label{eq:model_map}
\vartheta=\big(m(\theta),\nu\big),
\end{equation}
containing two types of parameters, (i) the parameters $m(\theta)$ determined by the system design, and (ii) the tunable parameters $\nu\in\mathcal{T}\subset\mathbb{R}^{n_\nu}$, which can be chosen independently of the system, such as the weights of the stage and terminal costs. The set $\mathcal{T}$ is compact and convex, and the tunable parameters are optimized jointly with the system design. A tunable parameter in a constraint that encodes a physical limit may only tighten this limit, which $\mathcal{T}$ enforces. For a parameter that is itself a design variable, such as a storage capacity in a bound or a \ac{pv} rating, which scales the production forecast, $m$ selects the corresponding component of $\theta$. For a prediction model computed from the design in closed form, such as a linearization about a design-dependent operating point or a model-order reduction of $f_\theta$, $m$ is an explicit function of $\theta$. The case of a prediction model identified from data of the system is addressed in Section~\ref{sec:sysid}.

\subsection{Co-Design Problem}\label{sec:codesign_problem}
For a realization of the initial state $x_0$ and the disturbances, the closed loop of the system~\eqref{eq:plant} under the policy~\eqref{eq:policy} has the operating cost over an episode of length $T$
\begin{equation}\label{eq:episode_cost}
G=\sum_{t=0}^{T-1}\ell^{\mathrm{D}}_\theta(x_t,u_t)+\ell^{\mathrm{D}}_{\theta,T}(x_T).
\end{equation}
The stage and terminal costs $\ell^{\mathrm{D}}_\theta$ and $\ell^{\mathrm{D}}_{\theta,T}$ evaluate the operation of the designed system and may differ from the costs $\ell_\vartheta$ and $\ell^N_\vartheta$ of the \ac{mpc}. They can depend on $\theta$ at given states and inputs. The initial state and the disturbances, $\omega\triangleq(x_0,w_0,\ldots,w_{T-1})$, have the joint distribution $\mathbb{P}_\omega$. The cost~\eqref{eq:episode_cost} is thus a realization of the closed-loop cost $G(\vartheta,\theta,\omega)$, a random variable, and for every $\omega$ the closed loop and $G$ are functions of $(\vartheta,\theta)$. The co-design objective is the expected operating cost (OPEX) plus the design cost (CAPEX) $\rho(\theta)\ge0$, for example the annualized investment,
\begin{equation}\label{eq:J}
J(\vartheta,\theta)\triangleq\mathbb{E}_\omega\big[G(\vartheta,\theta,\omega)\big]+\rho(\theta).
\end{equation}
The resulting co-design problem is
\begin{equation}\label{eq:codesign}
\min_{\theta\in\Theta,\,\nu\in\mathcal{T}}\;J(\vartheta,\theta),\quad\vartheta=\big(m(\theta),\nu\big).
\end{equation}
The operating costs and $\rho$ do not depend directly on the tunable parameters $\nu$. Fig.~\ref{fig:method} summarizes the setting. The design acts on the closed loop directly, through the system and the operating cost, and through the \ac{mpc} parameters $m(\theta)$, while the tunable parameters $\nu$ act through the \ac{mpc} only.
\begin{assumption}\label{ass:plant}
(i) The distribution $\mathbb{P}_\omega$ does not depend on $\theta$, and (ii) $f_\theta$, $\ell^{\mathrm{D}}_\theta$, $\ell^{\mathrm{D}}_{\theta,T}$ and $\rho$ are continuously differentiable in $(x,u,\theta)$ on a neighborhood of the closed-loop trajectories, including at the physical limits of the system, which are imposed through the constraints $h^u_\vartheta$ and $h^x_\vartheta$ in~\eqref{eq:mpc}.
\end{assumption}
Condition (i) excludes a dependence of the disturbance statistics on the design. It places no restriction on the distribution over time, and the disturbances $w_t$ need not be independent or identically distributed. Condition (ii) is needed for the differentiability of the closed loop of the system~\eqref{eq:plant} under the \ac{mpc} policy~\eqref{eq:policy}. Physical limits such as a storage capacity or a power rating are therefore imposed as \ac{mpc} constraints and not as nonsmooth saturations inside $f_\theta$. For a limit on a state, this requires that the \ac{mpc} predict this state exactly or tighten the constraint.

\subsection{Model Identification}\label{sec:sysid}
For model identification, the system is excited from a fixed initial state $x^{\mathrm{id}}_0$ under a fixed disturbance realization $w^{\mathrm{id}}_k$. The inputs $u^{\mathrm{id}}_k$ are a fixed sequence or are given by a continuously differentiable excitation law $u^{\mathrm{id}}_k=\pi^{\mathrm{id}}_\theta(x^{\mathrm{id}}_k,k)$, which may depend on the design. This generates the data $x^{\mathrm{id}}_{k+1}=f_\theta(x^{\mathrm{id}}_k,u^{\mathrm{id}}_k,w^{\mathrm{id}}_k)$, $k=0,\ldots,N_{\mathrm{id}}-1$. The identified model parameters $b\in\mathbb{R}^{n_b}$ are the regularized fit to these data
\begin{equation}\label{eq:sysid}
\begin{aligned}
b(\theta)&=\argmin_b\;L^{\mathrm{id}}(b;\theta),\\
L^{\mathrm{id}}(b;\theta)&\triangleq\tfrac12\textstyle\sum_{k=0}^{N_{\mathrm{id}}-1}\|r^{\mathrm{id}}_k\|^2+\tfrac{\beta}{2}\|b-b_0\|^2,
\end{aligned}
\end{equation}
with the residuals $r^{\mathrm{id}}_k\triangleq\hat f_\vartheta(x^{\mathrm{id}}_k,u^{\mathrm{id}}_k)-x^{\mathrm{id}}_{k+1}$, the regularization weight $\beta\ge0$ and a fixed prior $b_0$. In~\eqref{eq:sysid}, the prediction model $\hat f_\vartheta$ has the parameters $b$, and the data $x^{\mathrm{id}}_k$ and $u^{\mathrm{id}}_k$ depend on the design. Hence $b$ depends on $\theta$ and forms a block of $m(\theta)$. The fit defines a single-valued map $b(\theta)$ if its minimizer is unique. For a model affine in $b$, this holds if the excitation is persistent, so that the regressors span the parameter space, or if $\beta>0$ for weakly identifiable parameters; for a model nonlinear in $b$, uniqueness is assumed in Lemma~\ref{lem:sysid}. The excitation law, the disturbance realization and the model structure are held fixed across designs, and the excitation does not involve the \ac{mpc}. The fit~\eqref{eq:sysid} is therefore a function of $\theta$ alone, and $b$ does not depend on the policy. The same construction applies when the model parameters are trained on the data with another loss, or when the predictions use the data directly, as in a multi-step predictor constructed from the data; $b(\theta)$ is then given by the training or the data generation under the same excitation.

\section{Co-Design Gradient and Algorithm}\label{sec:gradient}
This section derives the co-design gradient from the sensitivity of the \ac{mpc} policy and the adjoints of the closed loop, and then gives the sensitivity of the model identification and the algorithm. Throughout, $\partial$ denotes a Jacobian and $\nabla$ a column gradient.

\subsection{Sensitivity of the MPC Policy}\label{sec:mpc_sens}
With $z\triangleq(\hat x_0,\ldots,\hat x_N,\hat u_0,\ldots,\hat u_{N-1})$ and $p\triangleq(x,\vartheta)$, problem~\eqref{eq:mpc} is the parametric \ac{nlp}
\begin{equation}\label{eq:nlp}
\begin{aligned}
\min_z\quad&\phi(z;p)\\
\text{s.t.}\quad&e(z;p)=0,\quad h(z;p)\le0,
\end{aligned}
\end{equation}
where $\phi$ is the cost of~\eqref{eq:mpc}, $e$ collects the equality constraints $x-\hat x_0$ and $\hat f_\vartheta(\hat x_k,\hat u_k)-\hat x_{k+1}$, and $h$ collects the inequality constraints $h^u_\vartheta(\hat x_k,\hat u_k)$ and $h^x_\vartheta(\hat x_k)$. Interior-point solvers compute the solution of~\eqref{eq:nlp} by solving primal-dual conditions equivalent to the optimality conditions of the barrier problem
\begin{equation}\label{eq:barrier}
\begin{aligned}
z^\star(p)=\argmin_z\quad&\phi(z;p)-\tau\textstyle\sum_i\log\big(-h_i(z;p)\big)\\
\text{s.t.}\quad&e(z;p)=0,
\end{aligned}
\end{equation}
for a decreasing barrier parameter $\tau>0$~\citep{forsgren2002interior,wachter2006implementation}. We take the \ac{mpc} to be the solution of~\eqref{eq:barrier} at a fixed $\tau>0$, at which the solver is terminated, as in barrier \ac{mpc}~\citep{wills2004barrier}, and~\eqref{eq:policy} refers to it from here on. The solution of~\eqref{eq:barrier} satisfies every inequality constraint strictly, each constraint has the positive multiplier $\mu_i=-\tau/h_i$, and the solution is a differentiable function of $p$ without reference to an active set, which the following assumption and lemma make precise. Wherever~\eqref{eq:nlp} satisfies the \ac{licq}, the \ac{sosc} and strict complementarity, the solution of~\eqref{eq:barrier} differs from that of~\eqref{eq:nlp} by terms of order $\tau$~\citep{forsgren2002interior}.

\begin{assumption}\label{ass:mpc}
The functions $\phi$, $e$ and $h$ are twice continuously differentiable in $(z,p)$. For $\mathbb{P}_\omega$-almost every $\omega$, problem~\eqref{eq:barrier} has a solution at the states the closed loop visits. These solutions satisfy \ac{licq} and \ac{sosc}, and the solution that defines the policy~\eqref{eq:policy} depends continuously on $p$. Here \ac{licq} of~\eqref{eq:barrier}, which has only equality constraints, means that $\partial_ze$ has full row rank, and \ac{sosc} that the Hessian of the Lagrangian of~\eqref{eq:barrier}, $\phi-\tau\sum_i\log(-h_i)+\lambda^\top e$, is positive definite on the null space of $\partial_ze$.
\end{assumption}
A solution of~\eqref{eq:barrier} exists only if the inequality constraints are strictly feasible at the visited state. State constraints that disturbances can render infeasible may need to be softened with an exact penalty~\citep{kerrigan2000soft}, with the slack variables included in the inputs $\hat u_k$. This softening keeps~\eqref{eq:barrier} strictly feasible and, wherever the hard constraints can be met and the penalty weight exceeds their multipliers in~\eqref{eq:barrier}, changes its solution only by terms of order $\tau$. \ac{licq} and \ac{sosc}, which are mild conditions on a well-posed formulation of~\eqref{eq:mpc}, make the solution of~\eqref{eq:barrier} a strict local minimizer that is continuously differentiable in $p$. For the tunable parameters of the \ac{mpc}, the set $\mathcal{T}$ must be chosen such that these conditions hold, for example with positive lower bounds on quadratic weights and upper bounds on tightenings. 
Problem~\eqref{eq:barrier} can be nonconvex and may then have several solutions. Where \ac{licq} and \ac{sosc} hold, the branch of solutions that defines the policy cannot merge with another branch, since the \ac{kkt} matrix of Lemma~\ref{lem:mpc_sens} is nonsingular. The continuity in Assumption~\ref{ass:mpc} requires in addition that the policy not switch to another branch, which holds, for example, when the \ac{kkt} point of~\eqref{eq:barrier} is unique. The conditions are required at the states the closed loop visits, which depend on $\omega$, and may fail on a set of realizations of measure zero, which does not affect $J$.
\begin{lemma}[Sensitivity of the MPC policy]\label{lem:mpc_sens}
Let $\xi\triangleq(z,\lambda,\mu)$, let $\mathcal{L}=\phi+\lambda^\top e+\mu^\top h$ be the Lagrangian of~\eqref{eq:nlp}, and let
\begin{equation}\label{eq:kkt}
\Psi(\xi;p)\triangleq\begin{bmatrix}\nabla_z\mathcal{L}(\xi;p)\\ e(z;p)\\ -\operatorname{diag}(\mu)\,h(z;p)-\tau\mathbf{1}\end{bmatrix}=0
\end{equation}
be the perturbed \ac{kkt} conditions of~\eqref{eq:nlp}, which are equivalent to the optimality conditions of~\eqref{eq:barrier} with $\mu_i=-\tau/h_i>0$. Under Assumption~\ref{ass:mpc}, the \ac{kkt} matrix $K\triangleq\partial_\xi\Psi$ is nonsingular at $\xi^\star(p)$, $\xi^\star$ is continuously differentiable near $p$, and
\begin{equation}\label{eq:mpc_sens}
\partial_p\xi^\star=-K^{-1}\partial_p\Psi,\quad \partial_p\pi=E_{u_0}\partial_p\xi^\star=\big[\partial_x\pi\;\;\partial_\vartheta\pi\big],
\end{equation}
with $E_{u_0}$ the matrix selecting $\hat u_0$, $\partial_x\pi$ the feedback gain of the \ac{mpc} and $\partial_\vartheta\pi$ the sensitivity of the applied input to the \ac{mpc} parameters at a fixed state.
\end{lemma}
Lemma~\ref{lem:mpc_sens} is the classical sensitivity result of~\citep[Thm.~3.2.2]{fiacco1983introduction} applied to~\eqref{eq:barrier}. By the continuity in Assumption~\ref{ass:mpc}, the policy~\eqref{eq:policy} stays on the differentiable branch of solutions that the \ac{ift} gives near $p$ and does not jump to another solution of~\eqref{eq:barrier}.

\subsection{Pathwise Gradient}\label{sec:pathwise}
The co-design gradient consists of the total derivatives $\mathrm{d}J/\mathrm{d}\theta$ and $\mathrm{d}J/\mathrm{d}\nu$ of the objective of~\eqref{eq:codesign} with respect to the design $\theta$ and the tunable parameters $\nu$. With the Jacobian $M_\theta\triangleq\partial_\theta\vartheta=\big[\partial_\theta m(\theta)^\top\;\,0\big]^\top$ of the \ac{mpc} parameters~\eqref{eq:model_map} with respect to the design, the chain rule gives
\begin{subequations}\label{eq:codesign_gradient}
\begin{align}
\frac{\mathrm{d}J}{\mathrm{d}\theta}&=\underbrace{\nabla_\theta J(\vartheta,\theta)}_{\text{direct design effect}}+\underbrace{M_\theta^\top\nabla_\vartheta J(\vartheta,\theta)}_{\text{policy effect}},\label{eq:chain_rule}\\
\frac{\mathrm{d}J}{\mathrm{d}\nu}&=\nabla_\nu J(\vartheta,\theta),\label{eq:chain_rule_nu}
\end{align}
\end{subequations}
where $\nabla_\theta J(\vartheta,\theta)$ is the gradient with respect to the design argument at fixed $\vartheta$, and $\nabla_\nu J(\vartheta,\theta)$ is the block of $\nabla_\vartheta J(\vartheta,\theta)$ for $\nu$. The direct effect in~\eqref{eq:chain_rule} represents the dependence of $f_\theta$, $\ell^{\mathrm{D}}_\theta$, $\ell^{\mathrm{D}}_{\theta,T}$ and $\rho$ on $\theta$. The policy effect  represents the change of the \ac{mpc} parameters with $\theta$, and it vanishes if they do not depend on the design, since then $M_\theta=0$. \Ac{ad} gives the rows of $\partial_\theta m$ for the components of $m(\theta)$ that are components of $\theta$ or closed-form reductions of $f_\theta$, and Section~\ref{sec:map_sens} gives those for an identified model. The tunable parameters affect $J$ only through $\vartheta$, which gives~\eqref{eq:chain_rule_nu}.

All terms in~\eqref{eq:codesign_gradient} can be computed by an adjoint approach. The input and state adjoints are the total derivatives $\bar u_t\triangleq\mathrm{d}G/\mathrm{d}u_t$ and $\bar x_t\triangleq\mathrm{d}G/\mathrm{d}x_t$ of the operating cost~\eqref{eq:episode_cost} along the closed-loop trajectory of a realization $\omega$, $x_{s+1}=f_\theta(x_s,u_s,w_s)$ and $u_s=\pi(x_s;\vartheta)$ for $s\ge t$. They satisfy $\bar x_T=\nabla\ell^{\mathrm{D}}_{\theta,T}(x_T)$ and, for $t=T-1,\ldots,0$,
\begin{equation}\label{eq:adjoints}
\begin{aligned}
\bar u_t&=\nabla_u\ell^{\mathrm{D}}_\theta(x_t,u_t)+\partial_uf_\theta(x_t,u_t,w_t)^\top\bar x_{t+1},\\
\bar x_t&=\nabla_x\ell^{\mathrm{D}}_\theta(x_t,u_t)+\partial_xf_\theta(x_t,u_t,w_t)^\top\bar x_{t+1}\\
&\quad+\partial_x\pi(x_t;\vartheta)^\top\bar u_t.
\end{aligned}
\end{equation}
Let $\delta u_t\triangleq\partial_\vartheta\pi(x_t;\vartheta)\,M_\theta$ be the design sensitivity of the input, the Jacobian of $\pi(x_t;m(\theta),\nu)$ with respect to $\theta$ at a fixed state, given by the product of the \ac{kkt} sensitivity $\partial_\vartheta\pi$ of Lemma~\ref{lem:mpc_sens} and the sensitivity $M_\theta$ of the \ac{mpc} parameters to the design; the change of $x_t$ with the design is accounted for by the adjoints of the earlier steps. Let $\partial_\nu\pi$ be the block of $\partial_\vartheta\pi$ for the tunable parameters $\nu$. The following proposition expresses the two terms of~\eqref{eq:chain_rule} and $\nabla_\nu J$ in these quantities.

\begin{proposition}[Co-design gradient]\label{prop:gradient}
Let $\mathcal{N}$ be a neighborhood of $(\vartheta,\theta)$ with $\vartheta$ given by~\eqref{eq:model_map}, let Assumption~\ref{ass:plant} hold for every $(\vartheta',\theta')\in\mathcal{N}$ and, for $\mathbb{P}_\omega$-almost every $\omega$, let Assumption~\ref{ass:mpc} hold at the states that the closed loop of~\eqref{eq:plant} at $\theta'$ under $\pi(\cdot;\vartheta')$ visits for all $(\vartheta',\theta')\in\mathcal{N}$, let $m$ be continuously differentiable, and let $\mathbb{E}_\omega\big[\sup_{(\vartheta',\theta')\in\mathcal{N}}\|\nabla_{(\vartheta,\theta)}G(\vartheta',\theta',\omega)\|\big]<\infty$, which allows differentiation under the expectation. Then $J$ is differentiable at $(\vartheta,\theta)$, \eqref{eq:codesign_gradient} holds, and
\begin{align}
\nabla_\theta J(\vartheta,\theta)&=\mathbb{E}_\omega\Big[\sum_{t=0}^{T-1}\big(\nabla_\theta\ell^{\mathrm{D}}_\theta(x_t,u_t)\nonumber\\
&\qquad+\partial_\theta f_\theta(x_t,u_t,w_t)^\top\bar x_{t+1}\big)\nonumber\\
&\qquad+\nabla_\theta\ell^{\mathrm{D}}_{\theta,T}(x_T)\Big]+\nabla\rho(\theta),\label{eq:direct}\\
M_\theta^\top\nabla_\vartheta J(\vartheta,\theta)&=\mathbb{E}_\omega\Big[\sum_{t=0}^{T-1}\delta u_t^\top\bar u_t\Big],\label{eq:policy_effect}\\
\nabla_\nu J(\vartheta,\theta)&{}=\mathbb{E}_\omega\Big[\sum_{t=0}^{T-1}\partial_\nu\pi(x_t;\vartheta)^\top\bar u_t\Big],\label{eq:tunable_gradient}
\end{align}
where $\bar u_t$ and $\bar x_t$ are given by~\eqref{eq:adjoints}.
\end{proposition}
The proof is in Appendix~\ref{app:proof_gradient}. The policy effect~\eqref{eq:policy_effect} is the expected sum of the input sensitivities $\delta u_t$ to the design, each weighted by the closed-loop marginal cost $\bar u_t$ of the input in that realization. The bound $\mathbb{E}_\omega[\sup_{\mathcal{N}}\|\nabla_{(\vartheta,\theta)}G\|]<\infty$ holds when $\mathcal{N}$ is compact, $\mathbb{P}_\omega$ has compact support and the derivatives of $f_\theta$, $\ell^{\mathrm{D}}_\theta$, $\ell^{\mathrm{D}}_{\theta,T}$ and $\pi$ are bounded on the $(x_t,u_t,\vartheta',\theta')$ visited by the closed loop.

\subsection{Sensitivity of the Model Identification}\label{sec:map_sens}
Proposition~\ref{prop:gradient} requires the sensitivity $\partial_\theta m$ of the \ac{mpc} parameters. If the prediction model is identified by~\eqref{eq:sysid}, its parameters $b$ are part of $m(\theta)$, and the following lemma gives their sensitivity $\partial_\theta b$.
\begin{lemma}[Sensitivity of the model identification]\label{lem:sysid}
Let $f_\theta$ and the excitation law $\pi^{\mathrm{id}}_\theta$ be continuously differentiable and $\hat f_\vartheta$ twice continuously differentiable. Let $S_k\triangleq\mathrm{d}x^{\mathrm{id}}_k/\mathrm{d}\theta$ and $U_k\triangleq\mathrm{d}u^{\mathrm{id}}_k/\mathrm{d}\theta$ be the total derivatives of the data with respect to the design, with $S_{k+1}=\partial_\theta f_\theta+\partial_xf_\theta\,S_k{}+\partial_uf_\theta\,U_k$ at $(x^{\mathrm{id}}_k,u^{\mathrm{id}}_k,w^{\mathrm{id}}_k)$ and $S_0=0$. Let $a_k\triangleq(x^{\mathrm{id}}_k,u^{\mathrm{id}}_k,\theta)$ collect the arguments of the model other than $b$, where the argument $\theta$ stands for the other components of $m(\theta)$, and let $A_k\triangleq\mathrm{d}a_k/\mathrm{d}\theta$ be its total derivative, with the blocks $S_k$, $U_k$ and $I$. Let $J_k\triangleq\partial_b\hat f_\vartheta(x^{\mathrm{id}}_k,u^{\mathrm{id}}_k)$, and let $F(b;\theta)\triangleq\nabla_bL^{\mathrm{id}}=\sum_kJ_k^\top r^{\mathrm{id}}_k+\beta(b-b_0)$, the gradient being taken with the other arguments held fixed. If the minimizer of~\eqref{eq:sysid} is unique on a neighborhood of $\theta$ and depends continuously on $\theta$, and the Hessian $H\triangleq\partial_bF$ of $L^{\mathrm{id}}$ is nonsingular at $b(\theta)$, and hence positive definite, since $b(\theta)$ is a minimizer, then $b$ is continuously differentiable on a neighborhood of $\theta$ and
\begin{equation}\label{eq:sysid_ift}
\partial_\theta b=-H^{-1}C,\qquad C\triangleq\partial_\theta F,
\end{equation}
where the derivatives of $\hat f_\vartheta$ are evaluated at $a_k$ and $\nabla^2_{bb}$, $\nabla^2_{ba}$ denote the Hessian blocks of the scalar $\hat f_\vartheta^\top r^{\mathrm{id}}_k$ with $r^{\mathrm{id}}_k$ fixed,
\begin{equation}\label{eq:sysid_HC}
\begin{aligned}
H&=\textstyle\sum_k\big[J_k^\top J_k+\nabla^2_{bb}(\hat f_\vartheta^\top r^{\mathrm{id}}_k)\big]+\beta I,\\
C&=\textstyle\sum_k\big[J_k^\top(\partial_a\hat f_\vartheta\,A_k-S_{k+1})+\nabla^2_{ba}(\hat f_\vartheta^\top r^{\mathrm{id}}_k)\,A_k\big].
\end{aligned}
\end{equation}
\end{lemma}
The proof is in Appendix~\ref{app:proof_sysid}. For a fixed input sequence, $U_k=0$, and for an excitation law, $U_k=\partial_\theta\pi^{\mathrm{id}}_\theta+\partial_x\pi^{\mathrm{id}}_\theta\,S_k$.
\begin{remark}\label{rem:affine}
If the model is affine in $b$,~\eqref{eq:sysid} becomes a linear least-squares problem whose closed-form solution provides $\partial_\theta b$ exactly. The matrix $H$ is positive definite when $\sum_kJ_k^\top J_k+\beta I$ dominates the residual-weighted Hessian terms of~\eqref{eq:sysid_HC}, which holds under persistent excitation or $\beta>0$ if the residuals are small or the model nearly linear in $b$. For model parameters trained on the same data with another loss,~\eqref{eq:sysid_ift} holds with the Hessian and the mixed derivative of that loss, provided the loss is twice continuously differentiable and its Hessian is nonsingular at the trained parameters. For a predictor constructed from the data directly, $\partial_\theta b$ consists of the data sensitivities $S_k$ and $U_k$.
\end{remark}

\subsection{Algorithm and Convergence}\label{sec:algorithm}
The expectation in~\eqref{eq:J} and its gradient can in general only be estimated from simulated episodes of the closed loop with sampled realizations of $\omega$. Algorithm~\ref{alg:codesign} therefore solves~\eqref{eq:codesign} by a stochastic gradient method based on Proposition~\ref{prop:gradient}. With independent samples $\omega^1,\ldots,\omega^E$ of $\mathbb{P}_\omega$ at every iteration, the gradient estimate $d_k$ of step 4 of Algorithm~\ref{alg:codesign} is, by~\eqref{eq:direct}--\eqref{eq:tunable_gradient}, unbiased for the co-design gradient~\eqref{eq:codesign_gradient}; a fixed weighted set of scenarios is the case of a $\mathbb{P}_\omega$ with finite support. Since $(\theta,\nu)$ is constrained to $\Theta\times\mathcal{T}$ in~\eqref{eq:codesign}, the update projects onto it with the Euclidean projection $\Pi_{\Theta\times\mathcal{T}}$. The gradient $d_k$ is computed by one reverse-mode \ac{ad} pass through the unrolled closed loop, the dashed arrows of Fig.~\ref{fig:method}, in which the \ac{mpc} is a differentiable layer and the map $m$ is part of the computational graph, at a cost independent of $n_\theta$ and $n_\nu$. For $v\in\mathbb{R}^{n_u}$, the \ac{vjp} of the policy follows from~\eqref{eq:mpc_sens} as one transposed solve,
\begin{equation}\label{eq:mpc_vjp}
(\partial_p\pi)^\top v=-(\partial_p\Psi)^\top K^{-\top}E_{u_0}^\top v,
\end{equation}
with the matrix $K$ factorized by the solver, so that each \ac{vjp} requires one back-substitution~\citep{andersson2018sensitivity,frey2025differentiable}; the sensitivities are exact only with the exact Hessian of the Lagrangian in $K$. For the identified model, the \ac{vjp} of~\eqref{eq:sysid_ift} with $\nabla_bJ$, the block of $\nabla_\vartheta J$ for $b$, requires one solve with the $n_b\times n_b$ matrix $H$ and, since $C^\top y=\nabla_\theta\big[y^\top F(b;\theta)\big]$ at fixed $b$ and $y$, one reverse-mode sweep through the identification experiment instead of forming the sensitivities $S_k$.

\begin{algorithm}[t]
\caption{Stochastic gradient co-design with an \ac{mpc}}
\label{alg:codesign}
\begin{algorithmic}[1]
\Require $\theta_0\in\Theta$, $\nu_0\in\mathcal{T}$; \ac{mpc}~\eqref{eq:mpc}; map $m$~\eqref{eq:model_map}; $\alpha_k$; $E$
\For{$k=0,1,2,\dots$}
  \State \textbf{\ac{mpc} update:} $\vartheta\gets(m(\theta_k),\nu_k)$, with the fit~\eqref{eq:sysid} if the model is identified
  \State \textbf{closed-loop simulations:} draw $\omega^1,\ldots,\omega^E\sim\mathbb{P}_\omega$ and simulate $x^e_{t+1}=f_{\theta_k}\big(x^e_t,\pi(x^e_t;\vartheta),w^e_t\big)$, $t=0,\ldots,T-1$
  \State \textbf{gradient:} $d_k\gets\frac{\mathrm{d}}{\mathrm{d}(\theta,\nu)}\Big[\frac1E\sum_eG(\vartheta,\theta,\omega^e)+\rho(\theta)\Big]$ at $(\theta_k,\nu_k)$, by Proposition~\ref{prop:gradient}
  \State \textbf{update:} $(\theta_{k+1},\nu_{k+1})\gets\Pi_{\Theta\times\mathcal{T}}\big[(\theta_k,\nu_k)-\alpha_kd_k\big]$
\EndFor
\end{algorithmic}
\end{algorithm}

The tunable parameters can be viewed as an implicit function $\nu^\star(\theta)$ of the design, defined by $\mathrm{d}J/\mathrm{d}\nu=0$ in~\eqref{eq:chain_rule_nu}. Problem~\eqref{eq:codesign} is then a bilevel problem that retunes the \ac{mpc} for every design, with the outer gradient~\eqref{eq:chain_rule} at $\nu^\star(\theta)$ by the envelope theorem. Both formulations share the first-order conditions of~\eqref{eq:codesign}, but Algorithm~\ref{alg:codesign} needs neither an inner tuning loop per design step nor a unique and differentiable implicit function $\nu^\star(\theta)$.

We now consider the convergence of Algorithm~\ref{alg:codesign}. By Lemma~\ref{lem:mpc_sens}, the \ac{mpc} policy is continuously differentiable in its parameters wherever Assumption~\ref{ass:mpc} holds, and the closed loop and $J$ are then continuously differentiable in the design and the tunable parameters. Algorithm~\ref{alg:codesign} is a projected stochastic gradient method on a smooth nonconvex objective. In the rest of this section, we show that, under the mild assumptions below and for a fixed set of scenarios, the iterates of Algorithm~\ref{alg:codesign} converge almost surely to the set of stationary points of the co-design problem~\eqref{eq:codesign}.

\begin{assumption}[]\label{ass:convergence}
(a) The functions of Assumption~\ref{ass:plant}(ii) and the map $m$ are twice continuously differentiable, and $\phi$, $e$ and $h$ three times.
(b) For all $(\theta,\nu)$ in an open neighborhood $\Theta_0$ of $\Theta\times\mathcal{T}$ and every $\omega$ in the support of $\mathbb{P}_\omega$, Assumption~\ref{ass:plant}(ii) holds, and the conditions~\eqref{eq:kkt} have at every visited $p=(x_t,\vartheta)$ a unique solution with $h<0$, at which Assumption~\ref{ass:mpc} holds.
(c) $M_\theta$ is evaluated exactly.
(d) $\mathbb{P}_\omega$ has finite support.
(e) The step sizes of Algorithm~\ref{alg:codesign} satisfy $\sum_k\alpha_k=\infty$ and $\sum_k\alpha_k^2<\infty$.
\end{assumption}
Condition (a) requires one derivative more than Assumptions~\ref{ass:plant} and~\ref{ass:mpc}, so that the gradient of $J$ is Lipschitz continuous near $\Theta\times\mathcal{T}$. For nonsmooth \ac{mpc} based on quadratic programs, convergence results rely instead on conservative Jacobians and definable functions~\citep{zuliani2025bpmpc,zuliani2026policy}. Condition (b) extends Assumption~\ref{ass:mpc} from the iterates to all designs near $\Theta\times\mathcal{T}$ and makes the \ac{mpc} policy uniquely defined at these designs. Condition (c) requires the closed-form Jacobian or~\eqref{eq:sysid_ift} with $H$ positive definite and excludes the Gauss--Newton approximation of~\eqref{eq:sysid_HC}. Condition (d) holds for a fixed set of weighted scenarios, and the step sizes in (e) are the standard diminishing ones of stochastic approximation, such as $\alpha_k=c/(k+1)$.
\begin{proposition}[Convergence]\label{prop:convergence}
Under Assumption~\ref{ass:convergence}, let $d_k$ be given by Algorithm~\ref{alg:codesign} with scenarios $\omega^1_k,\ldots,\omega^E_k$, $E\ge1$, that are drawn independently of the earlier iterations and make $d_k$ unbiased for~\eqref{eq:codesign_gradient}. Then, almost surely, every accumulation point $(\bar\theta,\bar\nu)$ of $(\theta_k,\nu_k)$ is stationary for~\eqref{eq:codesign}, that is, $\nabla J^\top\big((\theta,\nu)-(\bar\theta,\bar\nu)\big)\ge0$ for all $(\theta,\nu)\in\Theta\times\mathcal{T}$, where $\nabla J$ is the gradient of $J$ with respect to $(\theta,\nu)$ at $(\bar\theta,\bar\nu)$. Moreover, the stationarity residual $r_k\triangleq\big\|(\theta_k,\nu_k)-\Pi_{\Theta\times\mathcal{T}}\big[(\theta_k,\nu_k)-\nabla J\big]\big\|$, with $\nabla J$ at $(\theta_k,\nu_k)$, satisfies $r_k\to0$ almost surely.

\end{proposition}
The proof is in Appendix~\ref{app:convergence}. Proposition~\ref{prop:convergence} holds for every fixed $\tau>0$  but guarantees no rate of convergence.

\section{Policy Effect and Optimality Gap}\label{sec:shadow}
This section provides an interpretation of the policy effect in~\eqref{eq:chain_rule} through the multipliers of the \ac{mpc} and uses it to analyze the optimality of the co-design problem~\eqref{eq:codesign}.

\subsection{Interpretation of the Policy Effect}\label{sec:shadow_A}
The policy effect~\eqref{eq:policy_effect} weights each input sensitivity $\delta u_t$ by the closed-loop marginal cost $\bar u_t$ of the input. The \ac{mpc} provides its own prediction of this marginal cost through its multipliers, the shadow prices that it assigns to a relaxation of its constraints. Writing $\bar u_t$ as this prediction plus its error decomposes the policy effect into the shadow prices of the constraints that the design relaxes, a prediction-error term and a barrier term. The input $u_t=\hat u_0^\star(x_t,\vartheta)$ applied by the \ac{mpc} appears in the stage-0 input and mixed constraints $h^u_\vartheta(x,\hat u_0)\le0$ and, through $\hat x_1=\hat f_\vartheta(x,\hat u_0)$, in the stage-1 state constraints $h^x_\vartheta(\hat x_1)\le0$. We call them the one-step constraints,
\begin{equation}\label{eq:onestep}
g(x,u;\vartheta)\triangleq\begin{bmatrix}h^u_\vartheta(x,u)\\ h^x_\vartheta\big(\hat f_\vartheta(x,u)\big)\end{bmatrix},
\end{equation}
given for a generic input $u$. The stages $1,\ldots,N$ of~\eqref{eq:mpc} depend on $\hat u_0$ only through $\hat x_1$. Let the cost-to-go $\hat V_1(\hat x_1;\vartheta)$ be the optimal value of these stages in~\eqref{eq:barrier}, with the barrier terms of all their constraints except the stage-1 state constraints, which belong to~\eqref{eq:onestep}. The action-value function predicted by the \ac{mpc} is $\hat Q_t(x,u)\triangleq\ell_\vartheta(x,u)+\hat V_1(\hat f_\vartheta(x,u);\vartheta)$, and the applied input solves the one-step problem
\begin{equation}\label{eq:onestep_problem}
u_t=\argmin_u\;\hat Q_t(x_t,u)-\tau\textstyle\sum_i\log\big(-g_i(x_t,u;\vartheta)\big).
\end{equation}
Let $\tilde\lambda_1\triangleq\lambda_1-\partial_xh^x_\vartheta(\hat x_1)^\top\mu^x_1$, with $\lambda_1$ the multiplier of the first dynamics constraint in~\eqref{eq:kkt} and $\mu^x_1$ the multipliers of the stage-1 state constraints. Then $\nabla_{\hat x_1}\hat V_1(\hat x_1;\vartheta)=\tilde\lambda_1$ (Appendix~\ref{app:stationarity}). The marginal cost of the applied input predicted by the \ac{mpc} is therefore
\begin{equation}\label{eq:qhat}
\begin{aligned}
\hat q_t&\triangleq\nabla_u\hat Q_t(x_t,u_t)\\
&=\nabla_u\ell_\vartheta(x_t,u_t)+\partial_u\hat f_\vartheta(x_t,u_t)^\top\tilde\lambda_1,
\end{aligned}
\end{equation}
which has the form of the input adjoint $\bar u_t$ in~\eqref{eq:adjoints}, with $\hat f_\vartheta$, $\ell_\vartheta$ and $\tilde\lambda_1$ in place of $f_\theta$, $\ell^{\mathrm{D}}_\theta$ and $\bar x_{t+1}$. By the stationarity of~\eqref{eq:onestep_problem}, $\hat q_t$ is balanced by the multipliers $\mu_t\triangleq(\mu^u_0,\mu^x_1)$ of the one-step constraints in~\eqref{eq:kkt},
\begin{equation}\label{eq:reduced_stationarity}
\hat q_t+\partial_ug(x_t,u_t;\vartheta)^\top\mu_t=0.
\end{equation}

We write the cost of~\eqref{eq:mpc} in the units of the operating cost, so that $\hat q_t$ can be compared with $\bar u_t$. This is not a restriction, since multiplying the cost and $\tau$ in~\eqref{eq:barrier} by the same positive constant leaves the policy~\eqref{eq:policy} unchanged. The marginal-cost prediction error is
\begin{equation}\label{eq:defect}
\varepsilon_t\triangleq\bar u_t-\hat q_t.
\end{equation}
By~\eqref{eq:reduced_stationarity}, the \ac{mpc} predicts the cost $\delta u_t^\top\hat q_t=-\mu_t^\top\partial_ug\,\delta u_t$ for the input sensitivity $\delta u_t$. Differentiating $\mu_ig_i=-\tau$ in~\eqref{eq:kkt} at the fixed state gives $\mu_t^\top\partial_ug\,\delta u_t=-\mu_t^\top\partial_\vartheta g\,M_\theta$ up to a term of order $\tau$, where
\begin{equation}\label{eq:onestep_design}
\partial_\vartheta g(x,u;\vartheta)=\begin{bmatrix}\partial_\vartheta h^u_\vartheta(x,u)\\ \partial_\vartheta h^x_\vartheta(\hat x_1)+\partial_xh^x_\vartheta(\hat x_1)\,\partial_\vartheta\hat f_\vartheta(x,u)\end{bmatrix}
\end{equation}
is the relaxation of the one-step constraints at fixed $(x,u)$. The predicted cost is thus this relaxation weighted by $\mu_t$. Replacing $\bar u_t$ by $\hat q_t+\varepsilon_t$ in~\eqref{eq:policy_effect} gives the following decomposition.

\begin{proposition}[Closed-loop shadow prices]\label{prop:shadow_prices}
Let the assumptions of Proposition~\ref{prop:gradient} hold. Then
\begin{equation}\label{eq:shadow_prices}
\begin{aligned}
&M_\theta^\top\nabla_\vartheta J(\vartheta,\theta)\\
&\;=\mathbb{E}_\omega\Big[\sum_{t=0}^{T-1}\big(\partial_\vartheta g(x_t,u_t;\vartheta)\,M_\theta\big)^\top\mu_t\Big]+\mathbb{E}_\omega\Big[\sum_{t=0}^{T-1}\delta u_t^\top\varepsilon_t\Big]\\
&\;\quad-\tau\,\mathbb{E}_\omega\Big[\sum_{t=0}^{T-1}M_\theta^\top\nabla_\vartheta\textstyle\sum_i\log\mu_{i,t}\Big],
\end{aligned}
\end{equation}
where the gradient $\nabla_\vartheta\sum_i\log\mu_{i,t}$ is taken at the fixed state $x_t$ and follows from the sensitivity~\eqref{eq:mpc_sens} of the multipliers $\mu_t$ of the one-step constraints.
\end{proposition}
The left-hand side of~\eqref{eq:shadow_prices} is the policy effect~\eqref{eq:policy_effect}. We call the first term of~\eqref{eq:shadow_prices} the shadow-price term, the second the prediction-error term and the third the barrier term. The proof is in Appendix~\ref{app:proof_shadow}. The shadow-price term requires only the multipliers $\mu_t$, which the solver returns, and the design derivative $\partial_\vartheta g$ in~\eqref{eq:onestep_design}. The prediction-error term and the barrier term also require the \ac{kkt} sensitivity $\partial_\vartheta\pi$, and the barrier term collects the change of the multipliers with the design at a fixed state. As $\tau\to0$, the barrier term and the multipliers of the one-step constraints that are not active in~\eqref{eq:nlp} are of order $\tau$ at a fixed state wherever~\eqref{eq:nlp} satisfies \ac{licq}, \ac{sosc} and strict complementarity~\citep{fiacco1983introduction,forsgren2002interior}. These conditions fail at a state where the active one-step constraints have linearly dependent gradients in the input, for example where an input bound and a storage limit restrict the same input. 

The barrier term is then not guaranteed to vanish as $\tau\to0$. We refer to the sum of the last two terms of~\eqref{eq:shadow_prices} as the remainder. The decomposition~\eqref{eq:shadow_prices} is an identity and gives no bound on the remainder. The shadow-price term alone is therefore not an approximation of the policy effect. The decomposition~\eqref{eq:shadow_prices} has the following consequences for design variables of sizing problems, such as capacities and ratings, which typically appear only in the constraints of the \ac{mpc} and in $\rho$.

\begin{corollary}[Capacity-type design variables]\label{cor:fixed}
Consider a design variable $\theta_j$ on which only $\vartheta$ and $\rho$ depend. Then $[\nabla_\theta J(\vartheta,\theta)]_j=\partial\rho/\partial\theta_j$ in~\eqref{eq:direct} for every closed loop. The direct effect of $\theta_j$ reduces to its marginal design cost, and its marginal value is given by the policy effect alone. Under the assumptions of Proposition~\ref{prop:shadow_prices}, an optimal design of~\eqref{eq:codesign} at which $\theta_j$ can be increased and decreased within $\Theta$ satisfies
\begin{equation}\label{eq:zero_profit}
\begin{aligned}
\frac{\partial\rho}{\partial\theta_j}=-\mathbb{E}_\omega\Big[\sum_{t=0}^{T-1}&\big(\partial_\vartheta g(x_t,u_t;\vartheta)\,M_\theta e_j\big)^\top\mu_t+(\delta u_te_j)^\top\varepsilon_t\\
&-\tau(M_\theta e_j)^\top\nabla_\vartheta\textstyle\sum_i\log\mu_{i,t}\Big],
\end{aligned}
\end{equation}
with $e_j$ the $j$-th unit vector. The marginal design cost of $\theta_j$ is balanced by the shadow prices of the constraints that $\theta_j$ relaxes, summed along the closed loop and averaged over the realizations, up to the prediction-error and barrier terms.
\end{corollary}
The proof is in Appendix~\ref{app:proof_fixed}. For a capacity in the bound $\hat x_1\le\theta_j$, the shadow-price term of~\eqref{eq:zero_profit} is the expected sum of the multipliers of that bound along the closed loop, which gives the marginal value of the capacity. A gradient that omits the dependence of the \ac{mpc} on the design, $M_\theta=0$, has no policy effect. For $\theta_j$, it is then $\partial\rho/\partial\theta_j>0$, and a gradient method decreases $\theta_j$ to its lower bound. 

The following corollary considers the case of a deterministic system and an \ac{mpc} that predicts its closed loop exactly, in the limit $\tau\to0$.
\begin{corollary}[Exact MPC]\label{cor:exact}
Let the assumptions of Proposition~\ref{prop:gradient} hold and the system be deterministic ($w_t\equiv0$ and $x_0$ fixed). For every design near $\theta$, let $\hat f_{\vartheta}=f_\theta$ and $\ell_{\vartheta}=\ell^{\mathrm{D}}_\theta$ at $\vartheta$ given by~\eqref{eq:model_map}, let the prediction horizon of~\eqref{eq:mpc} extend to the end of the episode, $N=T-t$, with $\ell^N_{\vartheta}=\ell^{\mathrm{D}}_{\theta,T}$, and let problem~\eqref{eq:barrier} have a unique solution near the states of its closed loop. If the solution of~\eqref{eq:nlp} at the initial state $x_0$ satisfies \ac{licq}, \ac{sosc} and strict complementarity, then
\begin{equation}\label{eq:exact_total}
\lim_{\tau\to0}\frac{\mathrm{d}J}{\mathrm{d}\theta}=\nabla\rho(\theta)+M_\theta^\top\nabla_\vartheta\mathcal{L},
\end{equation}
where $\nabla_\vartheta\mathcal{L}$ is the gradient of the Lagrangian of~\eqref{eq:nlp} at $x_0$ with respect to the \ac{mpc} parameters, at its solution and multipliers. For every design variable $\theta_j$ on which $f_\theta$ does not depend, this limit is
\begin{equation}\label{eq:exact}
\lim_{\tau\to0}\Big[\frac{\mathrm{d}J}{\mathrm{d}\theta}\Big]_j=\big[\nabla_\theta J(\vartheta,\theta)\big]_j+\sum_{t=0}^{T-1}\big(\partial_\vartheta g\,M_\theta e_j\big)^\top\mu_t,
\end{equation}%
evaluated along the closed loop of~\eqref{eq:nlp} with its multipliers, which are nonzero only for the active constraints.
\end{corollary}
The proof is in Appendix~\ref{app:proof_exact}. For a capacity-type design variable $\theta_j$, $[\nabla_\theta J]_j=\partial\rho/\partial\theta_j$ by Corollary~\ref{cor:fixed}, so that, at an optimal design,~\eqref{eq:exact} states that the marginal design cost of $\theta_j$ equals the sum of the shadow prices of the active constraints that it relaxes.
\begin{remark}[Co-design with perfect foresight]\label{rem:foresight}
In Corollary~\ref{cor:exact}, the \ac{mpc} problem at time $t$ is the tail of the problem solved at $t=0$. The closed loop is the open-loop solution of that problem, and the multipliers of the one-step constraints along the closed loop are its multipliers. With the design as an additional variable, that problem is the joint co-design with perfect foresight, which optimizes the design and the input trajectory in one open-loop optimal control problem~\citep{herber2017nested}. The limit~\eqref{eq:exact_total} of the closed-loop gradient is the design derivative of the Lagrangian of this joint problem. Problem~\eqref{eq:codesign} and the joint problem therefore share the stationarity condition in $\theta$. Unlike~\eqref{eq:codesign}, the joint problem contains the system model over the whole episode, which excludes a complex simulator, and a simplified model makes the design suboptimal. For a stochastic system, it also treats the disturbances of each realization as known in advance, which no causal policy can achieve.
\end{remark}
\begin{remark}[Linear programs]\label{rem:lp}
With dynamics, costs and constraints that are linear in the states, the inputs and the design, the joint problem of Remark~\ref{rem:foresight} is a linear program, and~\eqref{eq:exact} is the classical rule that \textit{the marginal value of a capacity is the sum of its dual variables}~\citep{bloom1983solving}, from which Benders decomposition builds its cuts for storage sizing~\citep{fortenbacher2018optimal}. The conditions of Corollary~\ref{cor:exact} hold when the solution of the linear program at $x_0$ and its dual variables are unique. With an affine design cost, as in most sizing problems, the optimal design typically lies where the active set changes, for example where the power and the energy limits of a storage become active together. The dual variables are then not unique, and the classical rule holds for one choice of them only, whereas~\eqref{eq:zero_profit} holds at every $\tau>0$.
\end{remark}

\subsection{{Optimality of the Co-Design}}\label{sec:shadow_B}
In general, the \ac{mpc}~\eqref{eq:mpc} does not provide an optimal policy for the stochastic system~\eqref{eq:plant}. This section bounds the resulting optimality gap of the co-design problem~\eqref{eq:codesign} in terms of the prediction error of the \ac{mpc}, and relates the joint optimization of the tunable parameters to this prediction error.
\begin{assumption}\label{ass:markov}
The initial state and the disturbances $x_0,w_0,\ldots,w_{T-1}$ are mutually independent under $\mathbb{P}_\omega$.
\end{assumption}

Assumption~\ref{ass:markov} makes the state $x_t$ Markovian. Disturbances that are correlated in time satisfy this assumption once the quantities that predict them are counted as components of the state, as for the forecasts in Section~\ref{sec:mpc_policy}. For an arbitrary state $x$ and input $u$, let
\begin{equation}\label{eq:Q}
Q^\pi_t(x,u)\triangleq\ell^{\mathrm{D}}_\theta(x,u)+\mathbb{E}\Big[\textstyle\sum_{s=t+1}^{T-1}\ell^{\mathrm{D}}_\theta(x'_s,u'_s)+\ell^{\mathrm{D}}_{\theta,T}(x'_T)\Big]
\end{equation}
be the action-value function of the \ac{mpc} policy~\eqref{eq:policy} on the system~\eqref{eq:plant}, the expected operating cost of applying $u$ at the state $x$ at time $t$ and $\pi$ thereafter. The expectation is over $(w_t,\ldots,w_{T-1})$, and the trajectory starts at $x'_t=x$, $u'_t=u$ and follows $x'_{s+1}=f_\theta(x'_s,u'_s,w_s)$ with $u'_s=\pi(x'_s;\vartheta)$ for $s>t$. The prediction error at a state $x$ is
\begin{equation}\label{eq:defect_conditional}
\begin{aligned}
\bar\varepsilon_t(x)&\triangleq\nabla_uQ^\pi_t(x,\pi(x;\vartheta))-\hat q_t(x)\\
&=\nabla_uQ^\pi_t(x,\pi(x;\vartheta))+\partial_ug^\top\mu,
\end{aligned}
\end{equation}
where $\hat q_t(x)$ is~\eqref{eq:qhat} at the state $x$, and the second line follows from~\eqref{eq:reduced_stationarity}. We write $\bar\varepsilon_t$ for $\bar\varepsilon_t(x_t)$, which by Lemma~\ref{lem:defect}(b) is the conditional mean of $\varepsilon_t$ in~\eqref{eq:defect} given $x_t$.
\begin{lemma}[Prediction error]\label{lem:defect}
(a) Let Assumption~\ref{ass:mpc} hold at a state $x$ and let $Q^\pi_t(x,\cdot)$ be differentiable at $\pi(x;\vartheta)$. Then $\bar\varepsilon_t(x)=0$ if and only if $\pi(x;\vartheta)$ is a stationary point of the barrier problem
\begin{equation}\label{eq:Q_barrier}
\min_u\;Q^\pi_t(x,u)-\tau\textstyle\sum_i\log\big(-g_i(x,u;\vartheta)\big),
\end{equation}
which is the one-step problem~\eqref{eq:onestep_problem} of the \ac{mpc} with $Q^\pi_t$ in place of $\hat Q_t$. (b) Let Assumption~\ref{ass:markov} and the assumptions of Proposition~\ref{prop:gradient} hold, and let (i) $\mathbb{E}_\omega\|\bar u_t\|<\infty$, (ii) $\mathbb{E}_\omega[\|\delta u_t\|\,\|\varepsilon_t\|]<\infty$ and (iii) the gradient with respect to $u$ and the expectation in~\eqref{eq:Q} be interchangeable at $(x_t,u_t)$ almost surely. Then $\mathbb{E}[\varepsilon_t\,|\,x_t]=\bar\varepsilon_t$ almost surely for $\varepsilon_t$ in~\eqref{eq:defect}. Hence $\varepsilon_t$ can be replaced by $\bar\varepsilon_t$ in the prediction-error term of~\eqref{eq:shadow_prices}, which vanishes if $\bar\varepsilon_t=0$ for all $t$.
\end{lemma}
The proof is in Appendix~\ref{app:proof_defect}. By the second line of~\eqref{eq:defect_conditional}, $\bar\varepsilon_t(x)=0$ requires an input that is first-order optimal for $Q^\pi_t$ under the one-step constraints and, in addition, multipliers $\mu$ equal to the marginal values of these constraints. The prediction-error term of~\eqref{eq:shadow_prices} therefore measures the effect of a suboptimal input or an inaccurate multiplier on the design gradient. The part of $\varepsilon_t$ caused by the disturbances after time $t$ has zero mean given $x_t$ and drops out of this term, and only the systematic prediction error $\bar\varepsilon_t$ affects the design gradient.
\begin{proposition}[Optimality gap]\label{prop:optimality}
Let Assumption~\ref{ass:markov} hold, and let $\theta^\star\in\Theta$ and $\pi^\star$ minimize the objective~\eqref{eq:J} over the designs in $\Theta$ and the policies $u_t=\pi_t(x_t)$ whose closed loop on~\eqref{eq:plant} respects the physical limits of the system, with the closed loop $(x^\star_t,u^\star_t)$, $u^\star_t=\pi^\star_t(x^\star_t)$, and the optimal value $J^\star$. For a given $\nu\in\mathcal{T}$, let $\vartheta=(m(\theta^\star),\nu)$, and let $Q^\pi_t$ and $\bar\varepsilon_t$ be those of the \ac{mpc} at the design $\theta^\star$. Let (i) $(x^\star_t,u^\star_t)$ satisfy the one-step constraints of this \ac{mpc}, $g(x^\star_t,u^\star_t;\vartheta)\le0$, (ii) Assumption~\ref{ass:mpc} hold at the states $x^\star_t$, (iii) $g_i(x^\star_t,\cdot\,;\vartheta)$ be convex, (iv) $Q^\pi_t(x^\star_t,\cdot)$ be differentiable and $Q^\pi_t(x^\star_t,\cdot)+\tfrac{c_Q}{2}\|\cdot\|^2$ be convex for some $c_Q\ge0$ on the inputs that satisfy the one-step constraints, and (v) the expectations below be finite. Then the optimal value $J^{\mathrm{MPC}}$ of the co-design problem~\eqref{eq:codesign}, which uses the \ac{mpc}~\eqref{eq:policy} as the policy, satisfies
\begin{equation}\label{eq:optimality_bound}
\begin{aligned}
J^{\mathrm{MPC}}-J^\star&\le J(\vartheta,\theta^\star)-J^\star\\
&\le\mathbb{E}_\omega\Big[\sum_{t=0}^{T-1}\bar\varepsilon_t(x^\star_t)^\top\big(\pi(x^\star_t;\vartheta)-u^\star_t\big)\Big]\\
&\quad+\tau n_gT\\
&\quad+\tfrac{c_Q}{2}\,\mathbb{E}_\omega\Big[\textstyle\sum_{t=0}^{T-1}\|\pi(x^\star_t;\vartheta)-u^\star_t\|^2\Big],
\end{aligned}
\end{equation}
with $n_g$ the number of one-step constraints, and with $c_Q=0$ if $Q^\pi_t(x^\star_t,\cdot)$ is convex. The first term of the bound vanishes if the prediction error $\bar\varepsilon_t(x^\star_t)$ is zero for all $t$.
\end{proposition}
The proof is in Appendix~\ref{app:proof_optimality}. If the inputs that satisfy the one-step constraints lie in a set of diameter $D$, the first term of~\eqref{eq:optimality_bound} is at most $D\,\mathbb{E}_\omega\big[\sum_t\|\bar\varepsilon_t(x^\star_t)\|\big]$. For a convex $Q^\pi_t$, the optimality gap is then bounded by the prediction error at the optimal states, up to the term $\tau n_gT$. Note that the bound cannot be computed, since it is evaluated at the unknown optimal states and inputs $(x^\star_t,u^\star_t)$. It shows, however, that the \ac{mpc} needs a small prediction error only at the states that the optimal policy visits. If the \ac{mpc} applies the optimal inputs, $\pi(x^\star_t;\vartheta)=u^\star_t$ for all $t$, and its closed loop respects the physical limits, then $J^{\mathrm{MPC}}=J^\star$. 

Condition~(i) of Proposition~\ref{prop:optimality} requires that the optimal inputs satisfy the one-step constraints of the \ac{mpc}. It can fail if the prediction model is inexact or if a tunable parameter tightens a limit. Moreover, the bound holds for optimal solutions of~\eqref{eq:codesign}, whereas Algorithm~\ref{alg:codesign} converges to stationary points, which can have a larger gap.

Under the conditions of Corollary~\ref{cor:exact}, the exact \ac{mpc} applies the optimal inputs as $\tau\to0$, and the co-design with perfect foresight (Remark~\ref{rem:foresight}) is then optimal. For a stochastic system, an exact prediction model is neither sufficient nor necessary for an optimal \ac{mpc}. For discounted problems over an infinite horizon, an \ac{mpc} with an inexact model and a suitably modified cost can reproduce the optimal action-value function~\citep{gros2019data,anand2024optimality}, which motivates optimizing the tunable parameters of the cost jointly with the design. The following corollary gives the gradient of $J$ with respect to these parameters and relates it to the prediction error.
\begin{corollary}[Tunable cost parameters]\label{cor:cost}
Let $\nu_j$ be a tunable parameter on which only the costs $\ell_\vartheta$ and $\ell^N_\vartheta$ of~\eqref{eq:mpc} depend, $e_j$ the $j$-th unit vector and $\nabla_\nu$ the block of $\nabla_\vartheta$ for $\nu$. Under the assumptions of Proposition~\ref{prop:shadow_prices} and of Lemma~\ref{lem:defect} with $\partial_\nu\pi\,e_j$ in place of $\delta u_t$,
\begin{equation}\label{eq:cost_gradient}
\begin{aligned}
\frac{\mathrm{d}J}{\mathrm{d}\nu_j}=\mathbb{E}_\omega\Big[\sum_{t=0}^{T-1}&\big(\partial_\nu\pi(x_t;\vartheta)\,e_j\big)^\top\bar\varepsilon_t\\
&-\tau e_j^\top\nabla_\nu\textstyle\sum_i\log\mu_{i,t}\Big],
\end{aligned}
\end{equation}
which consists of a prediction-error term and a barrier term as in~\eqref{eq:shadow_prices}, without a shadow-price term.
\end{corollary}
The proof is in Appendix~\ref{app:proof_cost}.
\begin{remark}\label{rem:tuning}
Joint tuning also makes the prediction-error term of~\eqref{eq:shadow_prices} vanish for some design variables. At an optimal solution of~\eqref{eq:codesign} with $\nu$ in the interior of $\mathcal{T}$, the derivative~\eqref{eq:cost_gradient} is zero for every $\nu_j$. The prediction error is then orthogonal to the sensitivities $\partial_\nu\pi\,e_j$ of the input to the tunable parameters, in expectation along the closed loop and up to the barrier terms of~\eqref{eq:cost_gradient}. For a design variable $\theta_i$ whose input sensitivity $\delta u_te_i$ is a linear combination of these sensitivities with constant coefficients, the prediction-error term of $\theta_i$ in~\eqref{eq:shadow_prices} vanishes up to the barrier terms of~\eqref{eq:cost_gradient}.
\end{remark}

\section{Example: Sizing a Residential Energy System}\label{sec:example}
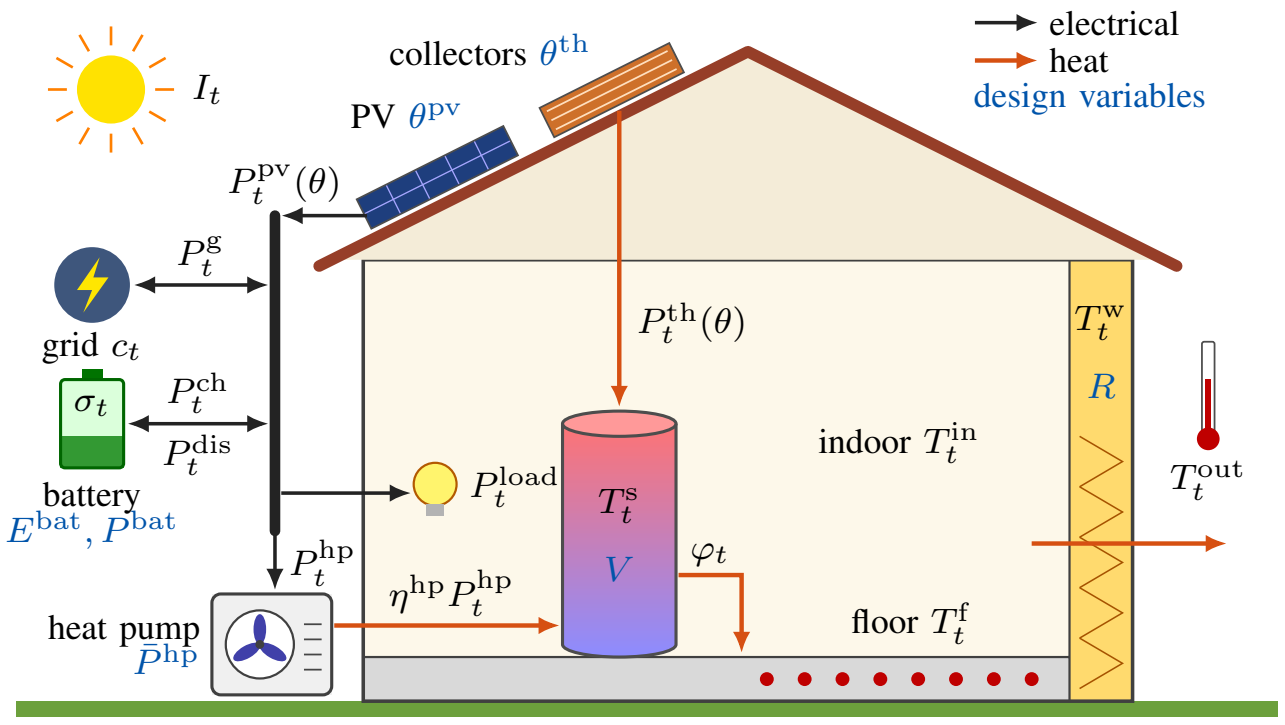
\begin{figure}[t]
\centering
\resizebox{\columnwidth}{!}{%
\definecolor{roofc}{RGB}{150,62,40}\definecolor{wallc}{RGB}{253,248,234}\definecolor{atticc}{RGB}{244,236,216}
\definecolor{insc}{RGB}{255,218,110}\definecolor{pvc}{RGB}{30,62,125}\definecolor{colc}{RGB}{206,112,42}
\definecolor{heatc}{RGB}{214,80,18}\definecolor{elc}{RGB}{35,35,35}\definecolor{desc}{RGB}{0,84,170}\definecolor{groundc}{RGB}{108,160,60}\definecolor{gridc}{RGB}{62,86,124}
\begin{tikzpicture}[x=1cm, y=1cm, font=\footnotesize, >={Latex[length=1.7mm,width=1.4mm]},
  el/.style={->, elc, line width=0.8pt}, heat/.style={->, heatc, line width=1pt}, lab/.style={inner sep=1pt}]
\fill[groundc] (0,-0.12) rectangle (10,0);
\fill[wallc] (2.75,0) rectangle (8.35,3.5);
\fill[gray!30] (2.75,0) rectangle (8.35,0.35);
\foreach \x in {5.95,6.25,...,8.2} \fill[red!75!black] (\x,0.175) circle (0.055);
\fill[insc] (8.35,0) rectangle (8.85,3.5);
\foreach \y in {0.1,0.5,...,1.7} \draw[orange!65!black, line width=0.35pt] (8.43,\y) -- (8.77,\y+0.2) -- (8.43,\y+0.4);
\draw[black!75, line width=0.8pt] (2.75,0) rectangle (8.85,3.5);
\draw[black!75, line width=0.5pt] (8.35,0) -- (8.35,3.5) (2.75,0.35) -- (8.35,0.35);
\fill[atticc] (2.5,3.5) -- (5.8,5.15) -- (9.1,3.5) -- cycle;
\draw[roofc, line width=2.6pt, line join=round, line cap=round] (2.4,3.45) -- (5.8,5.15) -- (9.2,3.45);
\begin{scope}[shift={(2.85,3.675)}, rotate=26.565]
  \fill[pvc] (0,0.08) rectangle (1.3,0.34);
  \foreach \u in {0.26,0.52,0.78,1.04} \draw[blue!35!white, line width=0.3pt] (\u,0.08) -- (\u,0.34);
  \draw[blue!35!white, line width=0.3pt] (0,0.21) -- (1.3,0.21);
  \draw[black!70, line width=0.4pt] (0,0.08) rectangle (1.3,0.34);
\end{scope}
\begin{scope}[shift={(4.3,4.4)}, rotate=26.565]
  \fill[colc] (0,0.08) rectangle (1.15,0.34);
  \foreach \v in {0.13,0.21,0.29} \draw[orange!25!white, line width=0.4pt] (0.04,\v) -- (1.11,\v);
  \draw[black!70, line width=0.4pt] (0,0.08) rectangle (1.15,0.34);
\end{scope}
\node[lab, anchor=south] at (3.1,4.5) {PV \textcolor{desc}{$\theta^{\mathrm{pv}}$}};
\node[lab, anchor=south east] at (4.6,5.0) {collectors \textcolor{desc}{$\theta^{\mathrm{th}}$}};
\fill[yellow!85!orange] (0.75,4.85) circle (0.27);
\foreach \a in {0,30,...,330} \draw[orange, line width=0.6pt] (0.75,4.85) ++(\a:0.35) -- ++(\a:0.15);
\node[lab, anchor=west] at (1.35,4.85) {$I_t$};
\draw[elc, line width=2.4pt, line cap=round] (2.05,1.35) -- (2.05,3.85);
\fill[gridc] (0.6,3.3) circle (0.3);
\fill[yellow!90!orange] (0.66,3.52) -- (0.48,3.26) -- (0.6,3.26) -- (0.53,3.08) -- (0.73,3.36) -- (0.61,3.36) -- cycle;
\node[lab, anchor=north] at (0.6,2.97) {grid $c_t$};
\draw[el, <->] (0.93,3.3) -- (2.0,3.3);
\node[lab, anchor=south] at (1.46,3.33) {$P^{\mathrm g}_t$};
\draw[el] (2.78,3.85) -- (2.1,3.85);
\node[lab, anchor=south east] at (2.62,3.9) {$P^{\mathrm{pv}}_t(\theta)$};
\fill[green!14] (0.35,1.85) rectangle (0.85,2.55);
\fill[green!50!black!80] (0.35,1.85) rectangle (0.85,2.1);
\fill[green!45!black] (0.52,2.55) rectangle (0.68,2.63);
\draw[green!40!black, line width=0.7pt, rounded corners=1pt] (0.35,1.85) rectangle (0.85,2.55);
\node[lab] at (0.6,2.34) {$\sigma_t$};
\node[lab, anchor=north, align=center] at (0.6,1.78) {battery\\[-1pt] \textcolor{desc}{$E^{\mathrm{bat}},P^{\mathrm{bat}}$}};
\draw[el, <->] (0.88,2.2) -- (2.0,2.2);
\node[lab, anchor=south] at (1.44,2.24) {$P^{\mathrm{ch}}_t$};
\node[lab, anchor=north] at (1.44,2.16) {$P^{\mathrm{dis}}_t$};
\fill[gray!12] (1.55,0.05) rectangle (2.5,0.85);
\draw[gray!50!black, line width=0.7pt, rounded corners=2pt] (1.55,0.05) rectangle (2.5,0.85);
\fill[white] (1.93,0.45) circle (0.27); \draw[gray!50!black, line width=0.5pt] (1.93,0.45) circle (0.27);
\foreach \a in {90,210,330} \fill[blue!55!black!75, rotate around={\a:(1.93,0.45)}] (2.05,0.45) ellipse (0.12 and 0.05);
\fill[gray!50!black] (1.93,0.45) circle (0.035);
\foreach \y in {0.25,0.37,...,0.7} \draw[gray!55!black, line width=0.4pt] (2.28,\y) -- (2.42,\y);
\node[lab, anchor=east, align=right] at (1.5,0.45) {heat pump\\[-1pt] \textcolor{desc}{$\bar P^{\mathrm{hp}}$}};
\draw[el] (2.05,1.33) -- (2.05,0.88);
\node[lab, anchor=west] at (2.12,1.1) {$P^{\mathrm{hp}}_t$};
\draw[el] (2.1,1.65) -- (3.13,1.65);
\fill[yellow!70] (3.32,1.72) circle (0.17); \draw[orange!70!black, line width=0.5pt] (3.32,1.72) circle (0.17);
\fill[gray!60] (3.25,1.47) rectangle (3.39,1.56);
\node[lab, anchor=west] at (3.55,1.7) {$P^{\mathrm{load}}_t$};
\shade[top color=red!55, bottom color=blue!45] (4.33,0.45) arc (180:360:0.45 and 0.1) -- (5.23,2.2) arc (0:-180:0.45 and 0.1) -- cycle;
\fill[red!40] (4.78,2.2) ellipse (0.45 and 0.1);
\draw[black!70, line width=0.7pt] (4.33,2.2) -- (4.33,0.45) arc (180:360:0.45 and 0.1) -- (5.23,2.2);
\draw[black!70, line width=0.7pt] (4.78,2.2) ellipse (0.45 and 0.1);
\node[lab] at (4.78,1.55) {$T^{\mathrm s}_t$};
\node[lab, text=desc] at (4.78,1.05) {$V$};
\draw[heat] (4.78,4.68) -- (4.78,2.33);
\node[lab, anchor=west] at (4.88,3.0) {$P^{\mathrm{th}}_t(\theta)$};
\draw[heat] (2.52,0.6) -- (4.31,0.6);
\node[lab, anchor=south] at (3.45,0.63) {$\eta^{\mathrm{hp}}P^{\mathrm{hp}}_t$};
\draw[heat] (5.25,1.0) -- (5.75,1.0) -- (5.75,0.38);
\node[lab, anchor=south] at (5.5,1.03) {$\varphi_t$};
\node[lab] at (7.1,0.62) {floor $T^{\mathrm f}_t$};
\node[lab] at (7.0,2.05) {indoor $T^{\mathrm{in}}_t$};
\node[lab] at (8.6,3.0) {$T^{\mathrm w}_t$};
\node[lab, text=desc] at (8.6,2.5) {$R$};
\draw[heat] (8.05,1.25) -- (9.6,1.25);
\fill[white] (9.4,2.12) rectangle (9.5,2.85); \draw[black!70, line width=0.4pt, rounded corners=0.5pt] (9.4,2.12) rectangle (9.5,2.85);
\fill[red!75!black] (9.45,2.08) circle (0.09); \fill[red!75!black] (9.43,2.1) rectangle (9.47,2.55);
\node[lab, anchor=north] at (9.45,1.95) {$T^{\mathrm{out}}_t$};
\draw[el] (7.6,5.38) -- (8.1,5.38); \node[lab, anchor=west] at (8.15,5.38) {electrical};
\draw[heat] (7.6,5.08) -- (8.1,5.08); \node[lab, anchor=west] at (8.15,5.08) {heat};
\node[lab, anchor=west, text=desc] at (7.55,4.78) {design variables};
\end{tikzpicture}
}
\caption{The house energy system with its components.}
\label{fig:house}
\end{figure}

This section evaluates the proposed co-design method on the residential energy system shown in Fig.~\ref{fig:house}, operated by an economic \ac{mpc}. The system consists of a battery, a \ac{hp}, a hot-water \ac{tes} tank, insulation, \ac{pv} panels and solar thermal collectors, with a total of fifteen design variables (see Table~\ref{tab:design}). The goal is to size these components so that the annualized investment plus the expected operating cost of the house under the \ac{mpc}, the objective~\eqref{eq:J}, is minimal. The design is optimized separately for four bidding zones of the Nordic electricity market, NO1 (Oslo), FI (Helsinki), DK1 (Aarhus) and SE4 (Malm\"o), each with the hourly spot prices~\citep{nordpool2026dayahead} of the five years 2021--2025 and the corresponding ERA5 weather data~\citep{zippenfenig2024openmeteo}.

\subsection{Problem Formulation}\label{sec:ex_setup}
\subsubsection{System}
The state $x_t=(T^{\mathrm f}_t,T^{\mathrm{in}}_t,T^{\mathrm w}_t,T^{\mathrm s}_t,\sigma_t)$ collects the temperatures of the floor, the indoor air, the wall and the water in the \ac{tes} tank, and the \ac{soc} of the battery, respectively. The input $u_t=(P^{\mathrm{ch}}_t,P^{\mathrm{dis}}_t,\varphi_t,P^{\mathrm{hp}}_t)$ collects the charging and discharging powers, the water flow from the \ac{tes} tank to the floor and the \ac{hp} power, respectively. The disturbance $w_t=(T^{\mathrm{out}}_t,I_t,c_t,P^{\mathrm{load}}_t,d_t)$ collects the outdoor temperature, the solar irradiance, the electricity spot price, the household electricity consumption and a disturbance of $T^{\mathrm{in}}_t$. The first three are hourly records of a historical year. The consumption of the appliances follows the VDEW standard load profile H0 with 4500\,kWh per year, and that of an electric hot-water heater a fixed daily tapping pattern with 3000\,kWh per year. The load $P^{\mathrm{load}}_t$ is their sum multiplied by a log-normal consumption factor, whose logarithm is a first-order autoregressive process with a standard deviation of 0.5 and a coefficient of 0.7 per hour. The dynamics~\eqref{eq:plant} are the explicit Euler discretization, with a step size of one hour, of a lumped thermal network and of the energy balance of the battery,
{\edef\exbs{\the\baselineskip}\small\baselineskip=\exbs\relax
\begin{subequations}\label{eq:house}
\begin{align}
T^{\mathrm{in}}_{t+1}&=T^{\mathrm{in}}_t+\textstyle\sum_{j\in\{\mathrm w,\mathrm f,\mathrm s\}}a_{\mathrm{i}j}(T^{j}_t-T^{\mathrm{in}}_t)+d_t,\\
T^{\mathrm w}_{t+1}&=T^{\mathrm w}_t+a_{\mathrm{wi}}(T^{\mathrm{in}}_t-T^{\mathrm w}_t)+R^{-1}(T^{\mathrm{out}}_t-T^{\mathrm w}_t),\\
T^{\mathrm f}_{t+1}&=T^{\mathrm f}_t+a_{\mathrm{fi}}(T^{\mathrm{in}}_t-T^{\mathrm f}_t)+a_{\mathrm{fs}}\varphi_t(T^{\mathrm s}_t-T^{\mathrm f}_t),\\
T^{\mathrm s}_{t+1}&=T^{\mathrm s}_t+a_{\mathrm{si}}(T^{\mathrm{in}}_t-T^{\mathrm s}_t)+\tfrac{0.4}{V}\varphi_t(T^{\mathrm f}_t-T^{\mathrm s}_t)+\tfrac{\dot Q_t}{C_{\mathrm s}(V)},\\
\sigma_{t+1}&=\sigma_t+\big(\eta_{\mathrm c}P^{\mathrm{ch}}_t-P^{\mathrm{dis}}_t/\eta_{\mathrm d}\big)/E^{\mathrm{bat}},
\end{align}
\end{subequations}}%
where the battery energy $E^{\mathrm{bat}}$, the \ac{tes} volume $V$ and the insulation $R$ are design variables (Table~\ref{tab:design}), $R^{-1}$ being the conductance of the wall to the outside. The $a_{ij}>0$ are heat-exchange coefficients, $\eta_{\mathrm c}$ and $\eta_{\mathrm d}$ the charging and discharging efficiencies, $C_{\mathrm s}(V)$ the heat capacity of the \ac{tes}, and $\dot Q_t=\eta^{\mathrm{hp}}(T^{\mathrm s}_t,T^{\mathrm{out}}_t)P^{\mathrm{hp}}_t+\eta^{\mathrm{th}}(T^{\mathrm s}_t)P^{\mathrm{th}}_t(\theta)$ its heat input. We assume the \ac{cop}
\begin{equation*}
\eta^{\mathrm{hp}}=s_{65}(T^{\mathrm s}_t)\big[1+4.5\big(1+\tanh\big(0.4-\tfrac{T^{\mathrm s}_t-T^{\mathrm{out}}_t}{60}\big)\big)\big]
\end{equation*}
and $\eta^{\mathrm{th}}=s_{90}(T^{\mathrm s}_t)$, where the smooth step $s_{\bar T}(T)=\tfrac12\big[1+\tanh(0.4(\bar T-T)-1)\big]$ stops the heating of the tank near $\bar T$, so that Assumption~\ref{ass:plant} holds. The solar powers are linear in the ratings on the five surfaces, $P^{\mathrm{pv}}_t(\theta)=\sum_j\theta^{\mathrm{pv}}_j\zeta_{j,t}$ and $P^{\mathrm{th}}_t(\theta)=\sum_j\theta^{\mathrm{th}}_j\zeta_{j,t}$, with $\zeta_{j,t}=\max(0,n_j^\top e_t)\,I_t/I_{\mathrm{ref}}$ the output per kW of rating on surface $j$, where $n_j$ is the normal of the surface, $e_t$ the direction of the sun and $I_{\mathrm{ref}}=800$\,W/m$^2$ the reference irradiance. The grid exchange is $P^{\mathrm g}_t=P^{\mathrm{hp}}_t+P^{\mathrm{ch}}_t-P^{\mathrm{dis}}_t+P^{\mathrm{load}}_t-P^{\mathrm{pv}}_t(\theta)$. The operating cost is the net electricity cost, the cost of imports minus the revenue from exports at different prices, with the positive part $(\cdot)_+$ smoothed at zero exchange, plus a comfort penalty,
\begin{equation}\label{eq:house_cost}
\ell^{\mathrm D}_\theta(x_t,u_t)=c^{\mathrm b}_t\big(P^{\mathrm g}_t\big)_+-c^{\mathrm s}_t\big(-P^{\mathrm g}_t\big)_++w_{\mathrm c}\big(T^{\mathrm{in}}_t-T^{\mathrm{ref}}\big)^2,
\end{equation}
with $c^{\mathrm b}_t=1.25c_t+0.05$\,EUR/kWh, the spot price with 25\,\% value-added tax plus a flat grid fee and electricity tax, $c^{\mathrm s}_t=c_t$, $w_{\mathrm c}=0.1$\,EUR/($^\circ$C)$^2$ and $T^{\mathrm{ref}}=23\,^\circ$C. The terminal cost $\ell^{\mathrm D}_{\theta,T}$ subtracts the value of the energy left in the battery and the \ac{tes} at the mean buying price $\bar c$.

\subsubsection{{Uncertainty}}
The \ac{mpc} uses only forecasts of the disturbances. Spot prices are published at 13:00 CET for the next day and forecast until then by those of the current day. The forecast errors of $T^{\mathrm{out}}$ and $I$ increase with the lead time, from a standard deviation of 0.3\,$^\circ$C and 9\,\% of the mean irradiance for the current hour to 0.7--1.3\,$^\circ$C and 20\,\% at 24\,h, as in archived ECMWF forecasts~\citep{zippenfenig2024openmeteo} for each city. The consumption factor has a coefficient of variation of 0.53 and is forecast by its conditional mean, and $d_t$ is autoregressive with a standard deviation of 0.18\,$^\circ$C. In each zone, $\mathbb{P}_\omega$ has finite support on the five years, each with 20 realizations of these errors and disturbances, with equal weights, and each episode is one year from the same initial state.

\subsubsection{Design}
The design variables are $\theta=(E^{\mathrm{bat}},P^{\mathrm{bat}},V,\bar P^{\mathrm{hp}},R,\theta^{\mathrm{pv}},\theta^{\mathrm{th}})\in\mathbb{R}^{15}$ (Table~\ref{tab:design}). The dynamics~\eqref{eq:house} depend on $E^{\mathrm{bat}}$, $V$, $R$ and $\theta^{\mathrm{th}}$, and the electricity cost~\eqref{eq:house_cost} depends on $\theta^{\mathrm{pv}}$. The variables $P^{\mathrm{bat}}$ and $\bar P^{\mathrm{hp}}$ appear only in the constraints of the \ac{mpc} and are thus the capacity-type variables of Corollary~\ref{cor:fixed}. The set $\Theta$ is the box of Table~\ref{tab:design} with a linear area limit per surface, shared by \ac{pv} and thermal collectors, and $\rho(\theta)=\sum_i\mathrm{CRF}_i\,c_i\theta_i$ is the annualized investment, with the capital recovery factors $\mathrm{CRF}_i$ for the lifetimes in Table~\ref{tab:design} and an interest rate of 4\,\%.

\begin{table}[t]
\caption{Design variables}
\label{tab:design}
\centering\scriptsize\setlength{\tabcolsep}{2.5pt}
\begin{tabular}{@{}llrrrr@{}}
\toprule
variable & symbol & nominal value & bounds & unit cost [EUR] & life [yr]\\
\midrule
battery energy [kWh] & $E^{\mathrm{bat}}$ & 20 & 1--100 & 400 & 15\\
battery power [kW] & $P^{\mathrm{bat}}$ & 5 & 0.5--20 & 300 & 15\\
\acs{tes} volume [m$^3$] & $V$ & 20 & 1--45 & 1000 & 30\\
\acs{hp} rating [kW] & $\bar P^{\mathrm{hp}}$ & 5 & 0.1--10 & 1000 & 20\\
wall insulation & $R$ & 10 & 1.2--20 & 750 & 40\\
\acs{pv} panels [kW] & $\theta^{\mathrm{pv}}$ & $(0,5,0,0,0)$ & area & 830 & 25\\
thermal collectors [kW] & $\theta^{\mathrm{th}}$ & $(4,4,0,0,0)$ & area & 430 & 20\\
\bottomrule
\end{tabular}
\end{table}

\subsubsection{MPC}
At $t$, with a horizon of $N=24$\,h, the \ac{mpc} solves
{\edef\exbs{\the\baselineskip}\small\baselineskip=\exbs\relax
\begin{equation}\label{eq:house_mpc}
\begin{aligned}
\min\;&\textstyle\sum_{k=0}^{N-1}\big(c^{\mathrm b}_k\hat P^{\mathrm b}_k-c^{\mathrm s}_k\hat P^{\mathrm s}_k+w_{\mathrm c}(\hat T^{\mathrm{in}}_k-T^{\mathrm{ref}}-\delta_k)^2\big)\\
&\quad+r(\hat u)+\ell^N_\vartheta(\hat x_N)\\
\text{s.t.}\;&\hat x_0=E_yx_t,\quad\hat x_{k+1}=\hat f_\vartheta(\hat x_k,\hat u_k),\\
&\hat P^{\mathrm b}_k-\hat P^{\mathrm s}_k=\hat P^{\mathrm{hp}}_k+\hat P^{\mathrm{ch}}_k-\hat P^{\mathrm{dis}}_k+P^{\mathrm{load}}_k-\hat P^{\mathrm{pv}}_k,\\
&0\le\hat P^{\mathrm{ch}}_k,\hat P^{\mathrm{dis}}_k\le P^{\mathrm{bat}},\;\;0\le\hat P^{\mathrm{hp}}_k\le\bar P^{\mathrm{hp}},\;\;\hat P^{\mathrm b}_k,\hat P^{\mathrm s}_k\ge0,\\
&0\le\hat\varphi_k\le\bar\varphi(V),\;\;0\le\hat\sigma_k\le1,\;\;\hat T^{\mathrm s}_k\le90\,^\circ\mathrm{C},
\end{aligned}
\end{equation}}%
where $c^{\mathrm b}_k$, $c^{\mathrm s}_k$ and $P^{\mathrm{load}}_k$ are the {forecasts for} time $t+k$, the import $\hat P^{\mathrm b}_k$ and the export $\hat P^{\mathrm s}_k$ are auxiliary inputs not applied to the system, $r$ collects small quadratic regularizers, $\bar\varphi(V)$ is the flow bound that keeps the Euler step of the \ac{tes} stable, and $E_y$ selects the measured states. The terminal cost ${\ell^N_\vartheta(\hat x_N)=-\bar c\big[E^{\mathrm{bat}}\hat\sigma_N+\tfrac14 C_{\mathrm s}(V)\hat T^{\mathrm s}_N/\mathrm{COP}_{\mathrm{ref}}\big]}$ values the stored energy at a reference \ac{cop} $\mathrm{COP}_{\mathrm{ref}}$. The comfort term tracks the set point $T^{\mathrm{ref}}+\delta_k$ with a daily profile of two harmonics,
\begin{equation}\label{eq:house_profile}
\delta_k=\textstyle\sum_{j=1}^{2}\big(\nu^{\mathrm c}_j\cos\tfrac{2\pi jh_{t+k}}{24}+\nu^{\mathrm s}_j\sin\tfrac{2\pi jh_{t+k}}{24}\big),
\end{equation}
where $h_{t+k}$ is the hour of the day at time $t+k$, and $\nu=(\nu^{\mathrm c}_1,\nu^{\mathrm s}_1,\nu^{\mathrm c}_2,\nu^{\mathrm s}_2)\in\mathcal{T}=[-0.5,0.5]^4$\,$^\circ$C are the tunable parameters. With $\nu=0$, the comfort term is that of~\eqref{eq:house_cost}, which does not depend on $\nu$. The \ac{mpc} parameters are $\vartheta=(m(\theta),\nu)$ with $m(\theta)=(b,E^{\mathrm{bat}},P^{\mathrm{bat}},\bar P^{\mathrm{hp}},\bar\varphi,\theta^{\mathrm{pv}},\theta^{\mathrm{th}})$, consisting of the coefficients $b$ of the prediction model, the bounds and the ratings $\theta^{\mathrm{pv}}$ and $\theta^{\mathrm{th}}$, which scale the solar forecasts. The conditions~\eqref{eq:kkt} are solved with Ipopt~\citep{wachter2006implementation} in CasADi~\citep{andersson2019casadi} at $\tau=2.4\times10^{-5}$, and $\partial_p\pi$ is obtained by~\eqref{eq:mpc_sens} from the factorized \ac{kkt} matrix with the exact Hessian. The one-step constraints~\eqref{eq:onestep} are the stage-0 rows of~\eqref{eq:house_mpc}, with the power balance of~\eqref{eq:house_mpc} as an equality row without a barrier term, and the three stage-1 state bounds composed with $\hat f_\vartheta$.

\subsubsection{Prediction Model}
The method is evaluated with two prediction models, for which the map $m$ of Section~\ref{sec:mpc_policy} is explicit and identified, respectively.
(i) The \emph{exact model} is the simulator itself, $\hat f_\vartheta=f_\theta$ with $E_y=I$; $m$ selects the bounds and the ratings and evaluates the coefficients in closed form, and $M_\theta$ follows by \ac{ad}.
(ii) The \emph{identified model} is a reduced thermal model fitted to data of the simulator at every design, the case of Lemma~\ref{lem:sysid}. It omits the wall node and predicts the measured $y_t=E_yx_t=(T^{\mathrm f}_t,T^{\mathrm{in}}_t,T^{\mathrm s}_t,\sigma_t)$ by
{\edef\exbs{\the\baselineskip}\small\baselineskip=\exbs\relax
\begin{subequations}\label{eq:house_id}
\begin{align}
T^{\mathrm{in}}_{t+1}&=T^{\mathrm{in}}_t+\textstyle\sum_{j\in\{\mathrm{out},\mathrm f,\mathrm s\}}b_{\mathrm{i}j}(T^{j}_t-T^{\mathrm{in}}_t),\\
T^{\mathrm f}_{t+1}&=T^{\mathrm f}_t+b_{\mathrm{fi}}(T^{\mathrm{in}}_t-T^{\mathrm f}_t)+b_{\mathrm{fs}}\varphi_t(T^{\mathrm s}_t-T^{\mathrm f}_t),\\
T^{\mathrm s}_{t+1}&=T^{\mathrm s}_t+b_{\mathrm{si}}(T^{\mathrm{in}}_t-T^{\mathrm s}_t)+b_{\mathrm{sf}}\varphi_t(T^{\mathrm f}_t-T^{\mathrm s}_t)+b_{\mathrm{sQ}}\dot Q_t,
\end{align}
\end{subequations}}%
with the battery equation~(\ref{eq:house}e) and the heat input $\dot Q_t$ of~\eqref{eq:house}. The model is affine in the eight coefficients $b$, which take the place of the $a_{ij}$, $0.4/V$ and $1/C_{\mathrm s}(V)$ of~\eqref{eq:house}. At every design, $b$ is fitted by~\eqref{eq:sysid}, with $\beta=10^{-8}$, to $N_{\mathrm{id}}=1008$ hourly transitions of the simulator in three two-week windows in winter, spring and summer, each from the same fixed initial state, under a fixed smooth thermostat law with pseudo-random set points and inputs scaled by the ratings. Since~\eqref{eq:house_id} is affine in $b$, the identification~\eqref{eq:sysid} has the closed form of Remark~\ref{rem:affine}, and $\partial_\theta b$ is given by~\eqref{eq:sysid_ift}, with $E_yx^{\mathrm{id}}_k$ and $E_yS_k$ in place of $x^{\mathrm{id}}_k$ and $S_k$ in the residuals and in $C$, since~\eqref{eq:house_id} predicts the measured states. The identified model has a one-day prediction error of 0.3 to 0.4\,$^\circ$C.

\subsubsection{Algorithm}
Algorithm~\ref{alg:codesign} is applied to $(\theta,\nu)$ with the five years simulated in parallel at every iteration, each with one random realization. The estimate $d_k$ is then unbiased for $\mathrm{d}J/\mathrm{d}(\theta,\nu)$. We start from the nominal design and $\nu_0=0$ and run 90 iterations with the step sizes $\alpha_k=0.003/(k+1)$, which satisfy Assumption~\ref{ass:convergence}(e), in coordinates scaled to $[0,1]$ by the bounds of $\Theta\times\mathcal{T}$. One iteration takes about two minutes on a 12-core AMD Ryzen~9 9900X CPU.

\begin{figure*}[t]
\centering
\includegraphics[width=\textwidth]{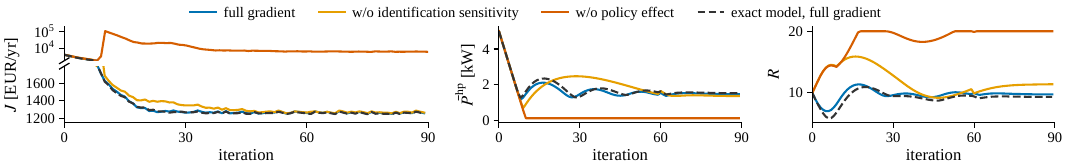}
\caption{Co-design iterations of Algorithm~\ref{alg:codesign} in NO1: the identified model~\eqref{eq:house_id} with the full gradient~\eqref{eq:chain_rule}, without the identification sensitivity ($\partial_\theta b=0$ in~\eqref{eq:sysid_ift}) and without the policy effect~\eqref{eq:policy_effect} ($M_\theta=0$ and $\nu=0$), and the exact model~\eqref{eq:house} with the full gradient and $\nu=0$. At each iteration, $J$ is evaluated on one realization per year, the same for all four. The $J$ axis is broken at 1800\,EUR per year and logarithmic above. Middle and right: \ac{hp} rating and insulation.}
\label{fig:chains}
\end{figure*}

\subsection{Results}\label{sec:ex_results}
\subsubsection{Designs}
Table~\ref{tab:designs} shows the results of Algorithm~\ref{alg:codesign} for the identified prediction model without tuning ($\nu=0$) and with the tunable parameters, and for the exact model with $\nu=0$. In all four zones, the three variants converge to nearly the same design, with the \ac{tes} at or near its lower bound, no solar thermal collectors and \ac{pv} at the area limits of the south wall and roof. With $\nu=0$, the identified model selects a smaller \ac{hp} rating and more insulation than the exact model in every zone, and its objective is higher because of a higher comfort penalty. Tuning $\nu$ removes 73 to 79\,\% of this difference in NO1 and FI and the entire difference in DK1 and SE4, and moves the design toward that of the exact model. In all four zones, the tuned profile~\eqref{eq:house_profile} lowers the set point by up to 0.2\,$^\circ$C at night and raises it by up to 0.3\,$^\circ$C in the early afternoon, and $\nu$ stays inside $\mathcal{T}$. 

Without the policy effect ($M_\theta=0$), the gradients of the \ac{hp} rating and the battery power reduce to their marginal investment costs, as stated after Corollary~\ref{cor:fixed}. As shown for NO1 in Fig.~\ref{fig:chains}, the \ac{hp} rating then decreases to its lower bound, at which the house can no longer be heated, and $J$ at the final design is about 5100\,EUR per year above the optimum. In DK1, the \ac{hp} rating and the battery power, which is inside its bounds at the optimum, are also at their lower bounds, and $J$ at the final design is about 3300\,EUR per year above the optimum. 

The gradient without the identification sensitivity sets ${\partial_\theta b=0}$. It keeps the dependence of the bounds and the forecasts on the design but treats the fitted coefficients as fixed. Since only the fitted coefficients of the \ac{mpc} depend on the insulation, it omits the policy effect of the insulation, which is 15.0\,EUR per unit and year in DK1 (Table~\ref{tab:decomp}), and therefore overestimates its marginal value. In NO1, it raises $R$ to 15.9 instead of 11.4, and its final design has $R=11.4$ instead of 9.8 and a $J$ higher by 7.2\,EUR per year. In DK1, its final design has $R=9.1$ instead of 6.8 and a $J$ higher by 13.6\,EUR per year.

\begin{table}[t]
\caption{Optimal designs}
\label{tab:designs}
\centering\scriptsize\setlength{\tabcolsep}{2.4pt}
\begin{tabular}{@{}llrrrrrr@{\hspace{6pt}}rr@{}}
\toprule
 & & \multicolumn{2}{c}{battery} & \acs{tes} & \acs{hp} & $R$ & \acs{pv} W & $J$ & comfort\\
 & & [kWh] & [kW] & [m$^3$] & [kW] & & [kW] & \multicolumn{2}{c}{[EUR/yr]}\\
\midrule
NO1 & identified, $\nu=0$ & 1.0 & 0.5 & 1.1 & 1.45 & 10.0 & 0 & 1285 & 134\\
 & identified, tuned & 1.0 & 0.5 & 1.1 & 1.46 & 9.8 & 0 & 1266 & 115\\
 & exact & 1.0 & 0.5 & 1.1 & 1.52 & 9.4 & 0 & 1261 & 102\\
\midrule
FI & identified, $\nu=0$ & 2.4 & 0.9 & 1.1 & 1.57 & 8.8 & 0 & 999 & 119\\
 & identified, tuned & 2.4 & 0.9 & 1.1 & 1.58 & 8.6 & 0 & 988 & 109\\
 & exact & 2.4 & 0.9 & 1.1 & 1.61 & 8.3 & 0 & 984 & 98\\
\midrule
DK1 & identified, $\nu=0$ & 3.9 & 1.2 & 1.0 & 1.07 & 7.0 & 4.7 & 569 & 121\\
 & identified, tuned & 4.0 & 1.2 & 1.0 & 1.11 & 6.8 & 4.8 & 547 & 98\\
 & exact & 3.7 & 1.1 & 1.0 & 1.13 & 6.5 & 4.9 & 547 & 90\\
\midrule
SE4 & identified, $\nu=0$ & 3.9 & 1.3 & 1.0 & 1.12 & 5.5 & 0 & 729 & 103\\
 & identified, tuned & 3.9 & 1.3 & 1.0 & 1.13 & 5.5 & 0 & 718 & 93\\
 & exact & 3.9 & 1.3 & 1.0 & 1.17 & 5.2 & 0 & 722 & 90\\
\bottomrule
\end{tabular}
\end{table}

\begin{figure*}[t]
\centering
\includegraphics[width=\textwidth]{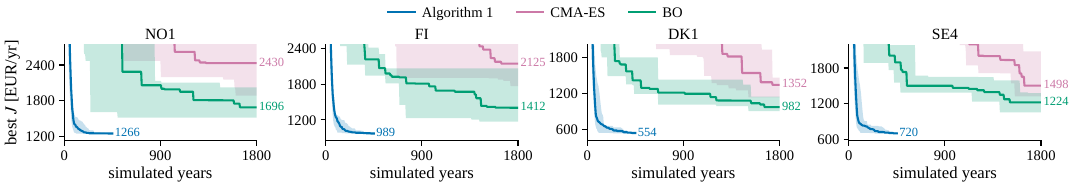}
\caption{Best objective against simulated years on the identified-model objective with the tunable parameters in the four zones: Algorithm~\ref{alg:codesign} (90 iterations) and two derivative-free methods, \ac{cmaes} and \ac{bo}, with 360 candidates, each from the same four random initial designs, with $J$ of an iteration or a candidate on one realization per year. Lines: median of the four runs; bands: their range; numbers: $J$ of the final design (median).}
\label{fig:baselines}
\end{figure*}

\subsubsection{Interpretation}
Table~\ref{tab:decomp} decomposes the co-design gradient~\eqref{eq:chain_rule} at the optimum of the identified model with the tunable parameters in DK1, into the direct effect~\eqref{eq:direct}, listed without $\partial\rho/\partial\theta$, and the policy effect~\eqref{eq:policy_effect}, split by~\eqref{eq:shadow_prices} into the shadow-price term and the prediction-error term. The prediction-error term also contains the small barrier term of~\eqref{eq:shadow_prices}. At the optimum, $\mathrm{d}J/\mathrm{d}\theta$ for each design variable strictly inside its bounds should vanish. Here it is below 3\,\% of $\partial\rho/\partial\theta$ and smaller than its standard error. Each row thus shows how much of the annualized cost of a variable is balanced by the direct effect and how much by the policy effect. The \ac{tes} volume is at its lower bound, where $\mathrm{d}J/\mathrm{d}\theta$ is positive.

The battery power and the \ac{hp} rating appear only in the bounds of~\eqref{eq:house_mpc}, and by Corollary~\ref{cor:fixed} their marginal value is the policy effect alone. By~\eqref{eq:shadow_prices}, this value is the sum over the hours of the shadow prices of their bounds, plus the prediction-error term and the barrier term. For both, the \ac{mpc} overestimates the marginal value of these capacities, since the multipliers of their bounds exceed $\partial\rho/\partial\theta$. The prediction-error term is the error of the marginal cost that the \ac{mpc} predicts over one day with the identified model and the forecasts (Lemma~\ref{lem:defect}). For the battery power, whose model is exact, it comes from the forecasts. Without forecast errors, it is $-1.3$, and the forecast errors lower the policy effect by 16.4 but the multipliers only by 3.4. The decomposition thus identifies the constraints that determine the marginal value of a capacity and the error in the marginal value predicted by the \ac{mpc}.

Of the parameters of the \ac{mpc}, only the coefficients $b$ of~\eqref{eq:house_id} depend on the insulation. Since the only stage-1 state bound that depends on $b$, $\hat T^{\mathrm s}_1\le90\,^\circ$C, is never active, the shadow-price term of the insulation is zero to the precision of the table, and its policy effect is the prediction-error term. This is the term that the gradient without the identification sensitivity lacks; in NO1 it is 11.5\,EUR per unit and year. In the \ac{mpc}, the \ac{pv} ratings only scale the solar forecasts, and their policy effect is below 0.2\,EUR per kW and year on every surface. The \ac{pv} on the west wall, inside its bounds in DK1, is sized by its direct effect alone.

The tunable parameters appear only in the cost of~\eqref{eq:house_mpc} and not in the one-step constraints~\eqref{eq:onestep}. By Corollary~\ref{cor:cost}, their gradient is a prediction-error term without a shadow-price term, and Algorithm~\ref{alg:codesign} changes the profile~\eqref{eq:house_profile} until this term vanishes. At the optimum for $\nu=0$ in DK1, the prediction-error terms are 12.3 for the \ac{hp}, 18.4 for the insulation and 22.3 for the \ac{tes} volume. Since we tune only the four parameters of the comfort term, the tuning reduces the prediction error of the identified model substantially but not entirely. It removes most of the difference from the exact model in Table~\ref{tab:designs}, but it cannot correct the predictions of the identified model at every hour, nor the errors of the forecasts.

\begin{table}[t]
\caption{Decomposition of $\mathrm{d}J/\mathrm{d}\theta$ in DK1 [EUR per unit and year]}
\label{tab:decomp}
\centering\scriptsize\setlength{\tabcolsep}{2.6pt}
\begin{tabular}{@{}lrrrrrr@{}}
\toprule
 & direct & policy & shadow & pred.\ err. & $\partial\rho/\partial\theta$ & $\mathrm{d}J/\mathrm{d}\theta$\\
\midrule
battery energy [kWh] & $-31.5$ & $-3.8$ & $-3.3$ & $-0.5$ & 36.0 & $0.6$\\
battery power [kW] & $0$ & $-27.6$ & $-39.3$ & $11.7$ & 27.0 & $-0.6$\\
\acs{hp} [kW] & $0$ & $-75.8$ & $-80.4$ & $4.6$ & 73.6 & $-2.2$\\
insulation $R$ & $-52.9$ & $15.0$ & $0$ & $15.0$ & 37.9 & $0$\\
\acs{tes} volume [m$^3$] & $-56.2$ & $4.1$ & $-7.9$ & $12.0$ & 57.8 & $5.7$\\
\bottomrule
\end{tabular}
\end{table}

\subsubsection{Comparison with Other Methods}
Fig.~\ref{fig:baselines} compares Algorithm~\ref{alg:codesign} with \ac{cmaes}~\citep{hansen2015evolution} (population 12, initial step 0.2 of the normalized box) and \ac{bo} with a \ac{gp} in Optuna~\citep{akiba2019optuna} on the same objective, variables $(\theta,\nu)$ and bounds. Each method is started from the same four initial designs, drawn at random in $\Theta$, with $\nu_0=0$; the evaluation of one candidate design simulates the five years, as in a single iteration of Algorithm~\ref{alg:codesign}. In every zone, Algorithm~\ref{alg:codesign} comes within 0.1\,\% of the optimum of Table~\ref{tab:designs} from at least two of the four initial designs and ends at most 3.2\,\% above it from the others, for which 90 iterations do not suffice. With $\nu=0$, it comes within 3.1\,\% of the optimum for $\nu=0$. \ac{bo} ends 20 to 110\,\% and \ac{cmaes} 48 to 192\,\% above the optimum with four times as many simulated years. From every initial design, Algorithm~\ref{alg:codesign} outperforms both derivative-free methods, with a final $J$ at least 15 to 37\,\% lower than their best run. 

We also compare Algorithm~\ref{alg:codesign} with the classical co-design approach with perfect foresight, which solves the joint problem of Remark~\ref{rem:foresight} on the five years without uncertainty. It optimizes $\theta$ by sequential quadratic programming and, for each $\theta$, solves one optimal control problem per year. Compared with this approach, Algorithm~\ref{alg:codesign} lowers $J$ by 1.8 to 4.8\,\% in the four zones on average.

\section{Conclusion}\label{sec:conclusion}
We considered the simulation-based co-design of a stochastic system and the \ac{mpc} that operates it. The design variables of the system are optimized jointly with the tunable parameters of the \ac{mpc}. We derived the exact co-design gradient by sensitivity analysis of the closed loop, the \ac{mpc} and the identification of the prediction model, and computed it by backpropagation through the closed loop. We showed that the contribution of the \ac{mpc} to this gradient can be decomposed into the closed-loop shadow prices of the design-dependent constraints and the error in the marginal cost that the \ac{mpc} predicts. We also showed that, for a deterministic system with an exact \ac{mpc}, the classical joint co-design with perfect foresight and the classical sizing rule based on dual variables follow as special cases. Based on this decomposition, we analyzed the optimality gap of the co-design. We proposed a stochastic gradient co-design algorithm based on the co-design gradient and showed its convergence to stationary designs. We evaluated it on the sizing of a residential energy system in four bidding zones of the Nordic electricity market, where it outperformed two derivative-free methods and the classical co-design with perfect foresight.

\appendices
\section{Proof of Proposition~\ref{prop:gradient}}\label{app:proof_gradient}
\begin{proof}
For a given $\omega$, let $(x_t,u_t)$ be the closed-loop trajectory, $u_t=\pi(x_t;\vartheta)$ and $x_{t+1}=f_\theta(x_t,u_t,w_t)$ for $t=0,\ldots,T-1$, at $\vartheta$ given by~\eqref{eq:model_map}. We abbreviate
\begin{equation*}
\begin{aligned}
\ell^{\mathrm D}_t&\triangleq\ell^{\mathrm D}_\theta(x_t,u_t), & \ell^{\mathrm D}_T&\triangleq\ell^{\mathrm D}_{\theta,T}(x_T),\\
f_t&\triangleq f_\theta(x_t,u_t,w_t), & \pi_t&\triangleq\pi(x_t;\vartheta),
\end{aligned}
\end{equation*}
and write $\nabla_\theta\ell^{\mathrm D}_t$, $\partial_xf_t$, $\partial_\vartheta\pi_t$, etc., for their partial derivatives evaluated along this trajectory.

By Assumptions~\ref{ass:plant} and~\ref{ass:mpc} and Lemma~\ref{lem:mpc_sens}, for $\mathbb{P}_\omega$-almost every $\omega$, the map $(\vartheta',\theta')\mapsto G(\vartheta',\theta',\omega)$ is continuously differentiable on $\mathcal{N}$ as a finite composition of continuously differentiable maps. Since $\mathbb{E}_\omega[\sup_{\mathcal{N}}\|\nabla_{(\vartheta,\theta)}G\|]<\infty$ and $\mathbb{P}_\omega$ does not depend on $\theta$, dominated convergence allows differentiation under the expectation. Hence $J$ is continuously differentiable on $\mathcal{N}$ with
\begin{equation*}
\nabla_\vartheta J=\mathbb{E}_\omega[\nabla_\vartheta G],\qquad\nabla_\theta J=\mathbb{E}_\omega[\nabla_\theta G]+\nabla\rho(\theta),
\end{equation*}
and the chain rule with the differentiable $m$ gives~\eqref{eq:codesign_gradient}.

Let $S_t\triangleq\mathrm{d}x_t/\mathrm{d}\theta$ and $U_t\triangleq\mathrm{d}u_t/\mathrm{d}\theta$, so that
\begin{equation*}
\begin{gathered}
S_0=0,\qquad U_t=\partial_x\pi_tS_t+\delta u_t,\\
S_{t+1}=\partial_\theta f_t+\partial_xf_tS_t+\partial_uf_tU_t.
\end{gathered}
\end{equation*}
By the chain rule,
\begin{equation*}
\frac{\mathrm{d}G}{\mathrm{d}\theta}=\sum_{t<T}\big(\nabla_\theta\ell^{\mathrm D}_t+S_t^\top\nabla_x\ell^{\mathrm D}_t+U_t^\top\nabla_u\ell^{\mathrm D}_t\big)+\nabla_\theta\ell^{\mathrm D}_T+S_T^\top\nabla\ell^{\mathrm D}_T .
\end{equation*}
Substituting
\begin{equation*}
\begin{aligned}
\nabla_x\ell^{\mathrm D}_t&=\bar x_t-\partial_xf_t^\top\bar x_{t+1}-\partial_x\pi_t^\top\bar u_t,\\
\nabla_u\ell^{\mathrm D}_t&=\bar u_t-\partial_uf_t^\top\bar x_{t+1},\\
\nabla\ell^{\mathrm D}_T&=\bar x_T
\end{aligned}
\end{equation*}
from~\eqref{eq:adjoints}, and using $U_t$ and $S_{t+1}$,
\begin{align*}
&\sum_{t<T}\big(S_t^\top\nabla_x\ell^{\mathrm D}_t+U_t^\top\nabla_u\ell^{\mathrm D}_t\big)+S_T^\top\nabla\ell^{\mathrm D}_T\\
&\quad=\sum_{t<T}\big(S_t^\top\bar x_t-S_{t+1}^\top\bar x_{t+1}\big)+S_T^\top\bar x_T\\
&\qquad+\sum_{t<T}\big(\delta u_t^\top\bar u_t+\partial_\theta f_t^\top\bar x_{t+1}\big),
\end{align*}
in which the first two terms telescope to $S_0^\top\bar x_0=0$. Hence
\begin{equation}\label{eq:app_decomp}
\frac{\mathrm{d}G}{\mathrm{d}\theta}=\sum_{t<T}\big(\nabla_\theta\ell^{\mathrm D}_t+\partial_\theta f_t^\top\bar x_{t+1}+\delta u_t^\top\bar u_t\big)+\nabla_\theta\ell^{\mathrm D}_T .
\end{equation}
Since the adjoints~\eqref{eq:adjoints} are defined along the fixed closed-loop trajectory $(x_t,u_t)$ and do not involve $S_t$ or $U_t$, the substitution above applies unchanged when $G$ is differentiated with respect to another variable. Only the recursions for $S_t$ and $U_t$ change.

Differentiating $G$ with respect to $\theta$ at fixed $\vartheta$ replaces $U_t$ by $\partial_x\pi_tS_t$, that is, sets $\delta u_t=0$ in the computation above, and gives
\begin{equation*}
\nabla_\theta G=\sum_{t<T}\big(\nabla_\theta\ell^{\mathrm D}_t+\partial_\theta f_t^\top\bar x_{t+1}\big)+\nabla_\theta\ell^{\mathrm D}_T ;
\end{equation*}
taking expectations and adding $\nabla\rho$ gives~\eqref{eq:direct}.

For the derivative with respect to $\vartheta$ at fixed $\theta$, $S_t\triangleq\partial x_t/\partial\vartheta$ and $U_t\triangleq\partial u_t/\partial\vartheta$ satisfy
\begin{equation*}
S_0=0,\quad U_t=\partial_x\pi_tS_t+\partial_\vartheta\pi_t,\quad S_{t+1}=\partial_xf_tS_t+\partial_uf_tU_t,
\end{equation*}
and the same substitution and telescoping give
\begin{equation*}
\nabla_\vartheta G=\sum_{t<T}\partial_\vartheta\pi_t^\top\bar u_t ;
\end{equation*}
taking expectations and multiplying by $M_\theta^\top$ gives~\eqref{eq:policy_effect}, and the block of $\mathbb{E}_\omega[\nabla_\vartheta G]$ for $\nu$ is~\eqref{eq:tunable_gradient}.
\end{proof}

\section{Proof of Lemma~\ref{lem:sysid}}\label{app:proof_sysid}
\begin{proof}
By the hypotheses on $f_\theta$, the excitation and $\hat f_\vartheta$, the data and $F$ are continuously differentiable in $(b,\theta)$, and $F(b(\theta);\theta)=0$ since $b(\theta)$ minimizes~\eqref{eq:sysid}. As $H=\partial_bF$ is nonsingular, the \ac{ift} gives a unique, continuously differentiable solution of $F(b;\theta')=0$ near $(b(\theta),\theta)$, with derivative $-H^{-1}C$, and the continuous minimizer $b(\theta')$ is this solution, which proves the differentiability of $b$ and~\eqref{eq:sysid_ift}.

For~\eqref{eq:sysid_HC}, the product rule applied to
\begin{equation*}
F=\sum_kJ_k^\top r^{\mathrm{id}}_k+\beta(b-b_0)
\end{equation*}
gives $J_k^\top J_k$ and $J_k^\top(\partial_a\hat f_\vartheta A_k-S_{k+1})$ from the residuals, $\nabla^2_{bb}(\hat f_\vartheta^\top r^{\mathrm{id}}_k)$ and $\nabla^2_{ba}(\hat f_\vartheta^\top r^{\mathrm{id}}_k)A_k$ from the derivatives of $J_k$ with respect to $b$ and, through $a_k$, to $\theta$, and $\beta I$ from the regularization. The recursion for $S_k$ is the chain rule applied to $x^{\mathrm{id}}_{k+1}=f_\theta(x^{\mathrm{id}}_k,u^{\mathrm{id}}_k,w^{\mathrm{id}}_k)$.
\end{proof}

\section{Proof of Proposition~\ref{prop:convergence}}\label{app:convergence}
To lighten the notation, in this proof $\theta$ denotes the pair $(\theta,\nu)$, $\Theta$ the set $\Theta\times\mathcal{T}$ and $m(\theta)$ the vector~\eqref{eq:model_map}. Let
\begin{equation*}
\Phi(\theta,\omega)\triangleq G(m(\theta),\theta,\omega)+\rho(\theta),
\end{equation*}
so that $J(\theta)=\mathbb{E}_\omega[\Phi(\theta,\omega)]$ by~\eqref{eq:J}, and let $\Theta_0$ be the open neighborhood of $\Theta$ in Assumption~\ref{ass:convergence}(b).

\emph{Step 1: smoothness.} By (d), $\omega$ takes finitely many values $\omega_i$. Hence
\begin{equation*}
J=\sum_i\mathbb{P}_\omega(\omega_i)\,\Phi(\cdot,\omega_i)
\end{equation*}
and the integrability condition of Proposition~\ref{prop:gradient} holds. Since $\phi$, $e$ and $h$ are three times continuously differentiable by (a), $\Psi$ in~\eqref{eq:kkt} is twice continuously differentiable, and the \ac{ift} gives, as in Lemma~\ref{lem:mpc_sens}, a twice continuously differentiable solution $\xi(p)$ of~\eqref{eq:kkt} near every visited $p$. By the uniqueness in (b), this solution defines the policy, which is thus twice continuously differentiable along the closed loop, and so are, by (a), the functions $\Phi(\cdot,\omega_i)$ and $J$ on $\Theta_0$.

By (c) and Proposition~\ref{prop:gradient}, step~4 of Algorithm~\ref{alg:codesign} computes
\begin{equation*}
d_k=\frac1E\sum_e\nabla\Phi(\theta_k,\omega^e_k).
\end{equation*}
Let $\mathcal{F}_k$ be the $\sigma$-algebra generated by the draws $\omega^e_j$, $e=1,\ldots,E$, of the iterations $j<k$ of Algorithm~\ref{alg:codesign}. Since $\theta_k$ depends only on these draws and $\omega^1_k,\ldots,\omega^E_k$ are independent of them and make $d_k$ unbiased,
\begin{equation*}
\mathbb{E}[d_k\,|\,\mathcal{F}_k]=\nabla J(\theta_k).
\end{equation*}
By the compactness of $\Theta$,
\begin{equation*}
\gamma\triangleq\max_i\sup_{\theta\in\Theta}\|\nabla\Phi(\theta,\omega_i)\|
\end{equation*}
is finite, so that
\begin{equation*}
\mathbb{E}[\|d_k-\nabla J(\theta_k)\|^2\,|\,\mathcal{F}_k]\le\mathbb{E}[\|d_k\|^2\,|\,\mathcal{F}_k]\le\gamma^2.
\end{equation*}

\emph{Step 2: convergence.} Let $\tilde J\triangleq\chi J$, extended by zero, with $\chi$ a smooth bump function that equals 1 near $\Theta$ and vanishes outside a compact subset of $\Theta_0$. By Step~1, $\tilde J$ is twice continuously differentiable with compact support, hence bounded below with a Lipschitz continuous gradient.

Since the iterates stay in $\Theta$, where $\tilde J=J$ and $\nabla\tilde J=\nabla J$, Algorithm~\ref{alg:codesign} is the proximal stochastic gradient method of~\citet[Sec.~3.3]{li2022unified} for minimizing $\tilde J+\delta_\Theta$ with the stochastic gradient $d_k$, where $\delta_\Theta$ is the indicator function of $\Theta$, whose proximal map is the projection onto $\Theta$. Its conditions (C.1)--(C.5) hold, (C.1) by the properties of $\tilde J$, (C.2) and (C.3) since $\delta_\Theta$ is convex, lower semicontinuous and zero on the closed convex set $\Theta$, (C.4) with $C=0$ and $D=\gamma^2$ by Step~1, and (C.5) by (e).

By~\citet[Cor.~3.6]{li2022unified}, the natural residual of $\tilde J+\delta_\Theta$ at $\theta_k$, whose norm is $r_k$, converges to zero almost surely. Since $r_k$ is continuous in $\theta_k$, almost surely every accumulation point $\bar\theta$ of $(\theta_k)$ satisfies
\begin{equation*}
\bar\theta=\Pi_\Theta\big(\bar\theta-\nabla J(\bar\theta)\big),
\end{equation*}
that is, $\nabla J(\bar\theta)^\top(\theta-\bar\theta)\ge0$ for all $\theta\in\Theta$.\qed

\section{Proofs for Section~\ref{sec:shadow}}\label{app:proofs_shadow}

\subsection{One-Step Problem}\label{app:stationarity}
With multipliers $\lambda_{k+1}$, $\mu^u_k$ and $\mu^x_k$, the stationarity condition in~\eqref{eq:kkt} with respect to $\hat x_1$ is
\begin{equation*}
\lambda_1=\tilde\lambda_1+\partial_xh^x_\vartheta(\hat x_1)^\top\mu^x_1,
\end{equation*}
where, for $N\ge2$,
\begin{equation}\label{eq:lambda_tilde}
\begin{aligned}
\tilde\lambda_1&=\nabla_x\ell_\vartheta(\hat x_1,\hat u_1)+\partial_x\hat f_\vartheta(\hat x_1,\hat u_1)^\top\lambda_2\\
&\quad+\partial_xh^u_\vartheta(\hat x_1,\hat u_1)^\top\mu^u_1,
\end{aligned}
\end{equation}
and $\tilde\lambda_1=\nabla\ell^N_\vartheta(\hat x_1)$ for $N=1$.

The stages $k\ge1$ of the solution of~\eqref{eq:barrier} satisfy the \ac{kkt} conditions and, by Assumption~\ref{ass:mpc}, \ac{licq} and \ac{sosc} of the problem that defines $\hat V_1$ at this $\hat x_1$. Hence $\hat V_1$ is continuously differentiable near $\hat x_1$, and $\nabla_{\hat x_1}\hat V_1(\hat x_1;\vartheta)=\tilde\lambda_1$ in~\eqref{eq:lambda_tilde}, the multiplier of the constraint that fixes $\hat x_1$~\citep[Thm.~3.4.1]{fiacco1983introduction}.

The terms of~\eqref{eq:barrier} that are not in $\hat V_1$ are
\begin{equation*}
\ell_\vartheta(x,\hat u_0)-\tau\sum_i\log\big(-g_i(x,\hat u_0;\vartheta)\big).
\end{equation*}
The first input of the solution of~\eqref{eq:barrier} is therefore a local minimizer of~\eqref{eq:onestep_problem}, whose stationarity condition is~\eqref{eq:reduced_stationarity}, since $\mu_ig_i=-\tau$ in~\eqref{eq:kkt}.

\subsection{Proof of Proposition~\ref{prop:shadow_prices}}\label{app:proof_shadow}
\begin{proof}
By~\eqref{eq:policy_effect}, the policy effect is $\mathbb{E}_\omega\sum_t\delta u_t^\top\bar u_t$. By~\eqref{eq:reduced_stationarity} and the definition of $\varepsilon_t$,
\begin{equation*}
\bar u_t=-\partial_ug^\top\mu_t+\varepsilon_t.
\end{equation*}
By~\eqref{eq:kkt}, each one-step constraint satisfies
\begin{equation*}
\mu_{i,t}\,g_i(x_t,\pi(x_t;\vartheta);\vartheta)=-\tau,
\end{equation*}
and both factors are continuously differentiable in $\vartheta$ at the fixed state $x_t$ by Lemma~\ref{lem:mpc_sens}. Differentiating with respect to $\vartheta$, multiplying by $M_\theta$ and using $g_i=-\tau/\mu_{i,t}$ gives
\begin{equation*}
\mu_{i,t}\,\partial_ug_i\,\delta u_t=-\mu_{i,t}\,\partial_\vartheta g_i\,M_\theta+\tau\,\partial_\vartheta(\log\mu_{i,t})\,M_\theta .
\end{equation*}
Summing over $i$ and transposing,
\begin{equation*}
\begin{aligned}
(\partial_ug\,\delta u_t)^\top\mu_t={}&-(\partial_\vartheta g\,M_\theta)^\top\mu_t\\
&+\tau M_\theta^\top\nabla_\vartheta\textstyle\sum_i\log\mu_{i,t}.
\end{aligned}
\end{equation*}
Therefore
\begin{equation*}
\begin{aligned}
\delta u_t^\top\bar u_t={}&(\partial_\vartheta gM_\theta)^\top\mu_t\\
&-\tau M_\theta^\top\nabla_\vartheta\textstyle\sum_i\log\mu_{i,t}+\delta u_t^\top\varepsilon_t,
\end{aligned}
\end{equation*}
and summing over $t$ and taking expectations gives~\eqref{eq:shadow_prices}.
\end{proof}

\subsection{Proof of Corollary~\ref{cor:fixed}}\label{app:proof_fixed}
\begin{proof}
Since only $\vartheta$ and $\rho$ depend on $\theta_j$, the $j$-th components of $\nabla_\theta\ell^{\mathrm{D}}_\theta$, $\partial_\theta f_\theta$ and $\nabla_\theta\ell^{\mathrm{D}}_{\theta,T}$ vanish, and~\eqref{eq:direct} gives $[\nabla_\theta J]_j=\partial\rho/\partial\theta_j$. At an optimal design at which $\theta_j$ can be increased and decreased within $\Theta$, $[\mathrm{d}J/\mathrm{d}\theta]_j=0$, and~\eqref{eq:zero_profit} is the $j$-th component of~\eqref{eq:chain_rule} with~\eqref{eq:shadow_prices} set to zero.
\end{proof}

\subsection{Proof of Corollary~\ref{cor:exact}}\label{app:proof_exact}
\begin{proof}
For a design near $\theta$, let $P_t(x)$ denote problem~\eqref{eq:barrier} with $p=(x,\vartheta)$ and horizon $N=T-t$. The stages $k\ge1$ of $P_t(x)$, without the stage-1 state constraints that belong to~\eqref{eq:onestep}, depend on $\hat u_0$ only through $\hat x_1=\hat f_\vartheta(x,\hat u_0)$ and form the problem $P_{t+1}(\hat x_1)$. By the principle of optimality~\citep{bertsekas2019reinforcement} and the uniqueness of the solutions, the stages $k\ge1$ of the solution of $P_t(x_t)$ are the solution of $P_{t+1}(\hat x_1)$, with the same multipliers, since~\eqref{eq:kkt} determines the multipliers from the solution. Since $w_t\equiv0$ and $\hat f_\vartheta=f_\theta$, $\hat x_1$ is the next state $x_{t+1}$. By induction over $t$, the closed loop from $x_0$ is the solution of $P_0(x_0)$, and the multipliers $\mu_t$ of the one-step constraints along the closed loop are multipliers of $P_0(x_0)$.

Let $V_0$ be the optimal value of $P_0(x_0)$ and let
\begin{equation*}
\mathcal{B}_0\triangleq-\tau\sum_{t=0}^{T-1}\sum_i\log\big(-g_i(x_t,u_t;\vartheta)\big)
\end{equation*}
collect the barrier terms of~\eqref{eq:barrier} along the closed loop, both as functions of the design. Since $\ell_\vartheta=\ell^{\mathrm D}_\theta$ and $\ell^N_\vartheta=\ell^{\mathrm D}_{\theta,T}$, $V_0$ is the operating cost~\eqref{eq:episode_cost} of the closed loop plus $\mathcal{B}_0$, so that
\begin{equation*}
J=V_0-\mathcal{B}_0+\rho
\end{equation*}
for the designs near $\theta$. The optimal value $V_0$ depends on the design through $\vartheta$ only, and its gradient with respect to $\vartheta$ is that of the Lagrangian of~\eqref{eq:barrier}~\citep{fiacco1983introduction}. Since $\mu_i=-\tau/h_i$, this gradient is $\nabla_\vartheta\mathcal{L}$ of Lemma~\ref{lem:mpc_sens} at the solution and multipliers of $P_0(x_0)$. Hence
\begin{equation*}
\frac{\mathrm{d}J}{\mathrm{d}\theta}=\nabla\rho+M_\theta^\top\nabla_\vartheta\mathcal{L}-\frac{\mathrm{d}\mathcal{B}_0}{\mathrm{d}\theta}.
\end{equation*}

Consider a design variable $\theta_j$ on which $f_\theta$ does not depend. Since $\hat f_\vartheta=f_\theta$ for the designs near $\theta$, $\partial_\vartheta\hat f_\vartheta\,M_\theta e_j=0$, and the $j$-th component of $M_\theta^\top\nabla_\vartheta\mathcal{L}$ contains only the derivatives of the costs and of the constraints. The derivatives of the costs and $\partial\rho/\partial\theta_j$ sum to $[\nabla_\theta J]_j$ in~\eqref{eq:direct}. By~\eqref{eq:onestep_design}, the derivatives of the constraints, weighted by their multipliers, sum to $\sum_t(\partial_\vartheta g\,M_\theta e_j)^\top\mu_t$, the $j$-th component of the shadow-price term of~\eqref{eq:shadow_prices}. Hence
\begin{equation*}
\Big[\frac{\mathrm{d}J}{\mathrm{d}\theta}\Big]_j=\big[\nabla_\theta J\big]_j+\sum_{t=0}^{T-1}\big(\partial_\vartheta g\,M_\theta e_j\big)^\top\mu_t-\frac{\mathrm{d}\mathcal{B}_0}{\mathrm{d}\theta_j},
\end{equation*}
and a comparison with~\eqref{eq:chain_rule} and~\eqref{eq:shadow_prices} shows that the $j$-th components of the prediction-error term and the barrier term sum to $-\mathrm{d}\mathcal{B}_0/\mathrm{d}\theta_j$.

Under \ac{licq}, \ac{sosc} and strict complementarity of~\eqref{eq:nlp} at $x_0$, the solution of $P_0(x_0)$, its multipliers and their derivatives with respect to $p$ are continuous in $(p,\tau)$ at $\tau=0$~\citep{fiacco1983introduction,forsgren2002interior}. By $\mu_ih_i=-\tau$ in~\eqref{eq:kkt},
\begin{equation*}
\frac{\mathrm{d}\mathcal{B}_0}{\mathrm{d}\theta}=\sum_i\mu_i\frac{\mathrm{d}h_i}{\mathrm{d}\theta}=-\sum_ih_i\frac{\mathrm{d}\mu_i}{\mathrm{d}\theta}\to0,
\end{equation*}
since $h_i\to0$ for the active constraints of~\eqref{eq:nlp} and $\mathrm{d}\mu_i/\mathrm{d}\theta\to0$ for the others. This gives~\eqref{eq:exact_total} and, for $\theta_j$ as above,~\eqref{eq:exact}.
\end{proof}

\subsection{Proof of Lemma~\ref{lem:defect}}\label{app:proof_defect}
\begin{proof}
At the state $x$, $\mu_ig_i=-\tau$ by~\eqref{eq:kkt}. The gradient of the barrier term of~\eqref{eq:Q_barrier} at $\pi(x;\vartheta)$ is then
\begin{equation*}
\sum_i\frac{\tau}{-g_i}\,\nabla_ug_i=\partial_ug^\top\mu.
\end{equation*}
The gradient of the objective of~\eqref{eq:Q_barrier} there is therefore
\begin{equation*}
\nabla_uQ^\pi_t+\partial_ug^\top\mu=\bar\varepsilon_t(x)
\end{equation*}
by the second line of~\eqref{eq:defect_conditional}, which proves (a).

For (b), by~\eqref{eq:plant} and~\eqref{eq:policy}, $x_t$ is a function of $(x_0,w_0,\ldots,w_{t-1})$, and $u_t$, $\hat q_t$ and $\delta u_t$ are functions of $x_t$; by Assumption~\ref{ass:markov}, $w_{t:T-1}\triangleq(w_t,\ldots,w_{T-1})$ is independent of $x_t$. Let $\Gamma_t(x,u,w_{t:T-1})$ be the cost in~\eqref{eq:Q} for one realization, so that
\begin{equation*}
Q^\pi_t(x,u)=\mathbb{E}[\Gamma_t(x,u,w_{t:T-1})]
\end{equation*}
and, by (iii),
\begin{equation*}
\nabla_uQ^\pi_t(x_t,u_t)=\mathbb{E}[\nabla_u\Gamma_t(x,u,w_{t:T-1})]
\end{equation*}
at $(x,u)=(x_t,u_t)$. Along the closed loop,
\begin{equation*}
G=\textstyle\sum_{s=0}^{t-1}\ell^{\mathrm{D}}_\theta(x_s,u_s)+\Gamma_t(x_t,u_t,w_{t:T-1}),
\end{equation*}
where the sum does not depend on $u_t$, so that, by the definition of the adjoint in Section~\ref{sec:pathwise},
\begin{equation*}
\bar u_t=\nabla_u\Gamma_t\big(x_t,\pi(x_t;\vartheta),w_{t:T-1}\big),
\end{equation*}
a function of $x_t$ and $w_{t:T-1}$.

Since $\bar u_t$ is integrable by (i) and $w_{t:T-1}$ is independent of $x_t$, the conditional expectation of $\bar u_t$ given $x_t$ is its expectation over $w_{t:T-1}$ at the fixed $x_t$~\citep[Ex.~4.1.7]{durrett2019probability}, that is, $\mathbb{E}[\bar u_t\,|\,x_t]=\nabla_uQ^\pi_t(x_t,u_t)$ almost surely. As $\hat q_t$ is a function of $x_t$,
\begin{equation*}
\begin{aligned}
\mathbb{E}[\varepsilon_t\,|\,x_t]&=\mathbb{E}[\bar u_t\,|\,x_t]-\hat q_t\\
&=\nabla_uQ^\pi_t(x_t,u_t)-\hat q_t=\bar\varepsilon_t
\end{aligned}
\end{equation*}
by~\eqref{eq:defect_conditional}. As $\delta u_t$ is a function of $x_t$ and $\delta u_t^\top\varepsilon_t$ is integrable by (ii),
\begin{equation*}
\begin{aligned}
\mathbb{E}_\omega[\delta u_t^\top\varepsilon_t]&=\mathbb{E}_\omega\big[\delta u_t^\top\mathbb{E}[\varepsilon_t\,|\,x_t]\big]\\
&=\mathbb{E}_\omega[\delta u_t^\top\bar\varepsilon_t],
\end{aligned}
\end{equation*}
and summing over $t$ gives the prediction-error term of~\eqref{eq:shadow_prices} with $\bar\varepsilon_t$ in place of $\varepsilon_t$. It vanishes if $\bar\varepsilon_t=0$ for all $t$.
\end{proof}

\subsection{{Proof of Proposition~\ref{prop:optimality}}}\label{app:proof_optimality}
\begin{proof}
In this proof, $f_\theta$, $\ell^{\mathrm{D}}_\theta$, $\ell^{\mathrm{D}}_{\theta,T}$, $\vartheta$, $Q^\pi_t$, $V^\pi_t$ and $\bar\varepsilon_t$ are all evaluated at the design $\theta=\theta^\star$. Let $V^\pi_t(x)\triangleq Q^\pi_t(x,\pi(x;\vartheta))$ for $t<T$ and $V^\pi_T\triangleq\ell^{\mathrm{D}}_{\theta,T}$, so that
\begin{equation*}
Q^\pi_t(x,u)=\ell^{\mathrm{D}}_\theta(x,u)+\mathbb{E}[V^\pi_{t+1}(f_\theta(x,u,w_t))]
\end{equation*}
by~\eqref{eq:Q} and Assumption~\ref{ass:markov}, and $J(\vartheta,\theta^\star)=\mathbb{E}_\omega[V^\pi_0(x_0)]+\rho(\theta^\star)$.

Along the closed loop of $\pi^\star$, $w_t$ is independent of $(x^\star_t,u^\star_t)$, so that
\begin{equation*}
\begin{aligned}
&\mathbb{E}_\omega[\ell^{\mathrm{D}}_\theta(x^\star_t,u^\star_t)+V^\pi_{t+1}(x^\star_{t+1})]\\
&\quad=\mathbb{E}_\omega[Q^\pi_t(x^\star_t,u^\star_t)].
\end{aligned}
\end{equation*}
Summing $\ell^{\mathrm{D}}_\theta(x^\star_t,u^\star_t)+V^\pi_{t+1}(x^\star_{t+1})-V^\pi_t(x^\star_t)$ over $t$ and taking expectations gives
\begin{equation*}
J^\star-J(\vartheta,\theta^\star)=\mathbb{E}_\omega\Big[\sum_{t=0}^{T-1}\big(Q^\pi_t(x^\star_t,u^\star_t)-Q^\pi_t(x^\star_t,\pi(x^\star_t;\vartheta))\big)\Big].
\end{equation*}

Let $\Delta_t\triangleq u^\star_t-\pi(x^\star_t;\vartheta)$, and let $g$, $\partial_ug$ and the multipliers $\mu$ of the \ac{mpc} be evaluated at $(x^\star_t,\pi(x^\star_t;\vartheta))$, which exist by (ii). Both $u^\star_t$ and $\pi(x^\star_t;\vartheta)$ satisfy the one-step constraints, by (i) and~\eqref{eq:kkt}. On these inputs, $Q^\pi_t(x^\star_t,\cdot)+\tfrac{c_Q}{2}\|\cdot\|^2$ is convex by (iv) and therefore lies above its tangent at $\pi(x^\star_t;\vartheta)$, which gives for the $t$-th term of the sum above
\begin{equation*}
\begin{aligned}
&Q^\pi_t(x^\star_t,u^\star_t)-Q^\pi_t(x^\star_t,\pi(x^\star_t;\vartheta))\\
&\quad\ge\nabla_uQ^\pi_t(x^\star_t,\pi(x^\star_t;\vartheta))^\top\Delta_t-\tfrac{c_Q}{2}\|\Delta_t\|^2,
\end{aligned}
\end{equation*}
and by~\eqref{eq:defect_conditional} at the state $x^\star_t$,
\begin{equation*}
\nabla_uQ^\pi_t(x^\star_t,\pi(x^\star_t;\vartheta))=\bar\varepsilon_t(x^\star_t)-\partial_ug^\top\mu.
\end{equation*}
By the convexity of $g_i$ in (iii) and $g_i(x^\star_t,u^\star_t;\vartheta)\le0$ in (i),
\begin{equation*}
\partial_ug_i\,\Delta_t\le g_i(x^\star_t,u^\star_t;\vartheta)-g_i\le-g_i,
\end{equation*}
and $\mu_i>0$ with $\mu_ig_i=-\tau$ by~\eqref{eq:kkt} gives $\mu^\top\partial_ug\,\Delta_t\le n_g\tau$. The $t$-th term is therefore at least
\begin{equation*}
\bar\varepsilon_t(x^\star_t)^\top\Delta_t-n_g\tau-\tfrac{c_Q}{2}\|\Delta_t\|^2,
\end{equation*}
which gives the second inequality of~\eqref{eq:optimality_bound}. The first holds since $(\theta^\star,\nu)$ is a feasible point of~\eqref{eq:codesign}.
\end{proof}

\subsection{Proof of Corollary~\ref{cor:cost}}\label{app:proof_cost}
\begin{proof}
By~\eqref{eq:tunable_gradient},
\begin{equation*}
\frac{\mathrm{d}J}{\mathrm{d}\nu_j}=\mathbb{E}_\omega\sum_t\big(\partial_\nu\pi(x_t;\vartheta)\,e_j\big)^\top\bar u_t,
\end{equation*}
so that the proofs of Proposition~\ref{prop:shadow_prices} and Lemma~\ref{lem:defect} apply with $\partial_\nu\pi\,e_j$, a function of $x_t$, in place of $\delta u_t$. The shadow-price term vanishes since $g$ in~\eqref{eq:onestep} does not depend on the costs of~\eqref{eq:mpc}.
\end{proof}

\bibliographystyle{IEEEtranN}
\bibliography{mbrl}

\begin{thebibliography}{35}
\providecommand{\natexlab}[1]{#1}
\providecommand{\url}[1]{#1}
\csname url@samestyle\endcsname
\providecommand{\newblock}{\relax}
\providecommand{\bibinfo}[2]{#2}
\providecommand{\BIBentrySTDinterwordspacing}{\spaceskip=0pt\relax}
\providecommand{\BIBentryALTinterwordstretchfactor}{4}
\providecommand{\BIBentryALTinterwordspacing}{\spaceskip=\fontdimen2\font plus
\BIBentryALTinterwordstretchfactor\fontdimen3\font minus \fontdimen4\font\relax}
\providecommand{\BIBforeignlanguage}[2]{{%
\expandafter\ifx\csname l@#1\endcsname\relax
\typeout{** WARNING: IEEEtranN.bst: No hyphenation pattern has been}%
\typeout{** loaded for the language `#1'. Using the pattern for}%
\typeout{** the default language instead.}%
\else
\language=\csname l@#1\endcsname
\fi
#2}}
\providecommand{\BIBdecl}{\relax}
\BIBdecl

\bibitem[Herber and Allison(2019)]{herber2017nested}
D.~R. Herber and J.~T. Allison, ``Nested and simultaneous solution strategies for general combined plant and control design problems,'' \emph{J. Mech. Des.}, vol. 141, no.~1, p. 011402, 2019.

\bibitem[Fathy et~al.(2001)Fathy, Reyer, Papalambros, and Ulsoy]{fathy2001coupling}
H.~K. Fathy, J.~A. Reyer, P.~Y. Papalambros, and A.~G. Ulsoy, ``On the coupling between the plant and controller optimization problems,'' in \emph{Proc. Amer. Control Conf. (ACC)}, vol.~3, 2001, pp. 1864--1869.

\bibitem[Falugi et~al.(2025)Falugi, O'Dwyer, Zagorowska, Kerrigan, Nie, Strbac, and Shah]{falugi2025robust}
P.~Falugi \emph{et~al.}, ``Robust co-design framework for buildings operated by predictive control,'' \emph{Energy Build.}, vol. 346, p. 116144, 2025.

\bibitem[Diangelakis et~al.(2017)Diangelakis, Burnak, Katz, and Pistikopoulos]{diangelakis2017process}
N.~A. Diangelakis, B.~Burnak, J.~Katz, and E.~N. Pistikopoulos, ``Process design and control optimization: A simultaneous approach by multi-parametric programming,'' \emph{AIChE J.}, vol.~63, no.~11, pp. 4827--4846, 2017.

\bibitem[Tsai and Malak(2023)]{tsai2023control}
Y.-K. Tsai and R.~J. Malak, ``Control co-design with approximate explicit model predictive controllers,'' in \emph{Proc. ASME Int. Design Eng. Tech. Conf. (IDETC-CIE)}, 2023, paper V03AT03A001.

\bibitem[Bemporad et~al.(2002)Bemporad, Morari, Dua, and Pistikopoulos]{bemporad2002explicit}
A.~Bemporad, M.~Morari, V.~Dua, and E.~N. Pistikopoulos, ``The explicit linear quadratic regulator for constrained systems,'' \emph{Automatica}, vol.~38, no.~1, pp. 3--20, 2002.

\bibitem[Palma-Flores and Ricardez-Sandoval(2022)]{palmaflores2022integration}
O.~Palma-Flores and L.~A. Ricardez-Sandoval, ``Integration of design and {NMPC}-based control for chemical processes under uncertainty: An {MPCC}-based framework,'' \emph{Comput. Chem. Eng.}, vol. 162, p. 107815, 2022.

\bibitem[Fletcher et~al.(2006)Fletcher, Leyffer, Ralph, and Scholtes]{fletcher2006local}
R.~Fletcher, S.~Leyffer, D.~Ralph, and S.~Scholtes, ``Local convergence of {SQP} methods for mathematical programs with equilibrium constraints,'' \emph{SIAM J. Optim.}, vol.~17, no.~1, pp. 259--286, 2006.

\bibitem[Ha et~al.(2018)Ha, Coros, Alspach, Kim, and Yamane]{ha2018computational}
S.~Ha, S.~Coros, A.~Alspach, J.~Kim, and K.~Yamane, ``Computational co-optimization of design parameters and motion trajectories for robotic systems,'' \emph{Int. J. Robot. Res.}, vol.~37, no. 13--14, pp. 1521--1536, 2018.

\bibitem[Kotary et~al.(2026)Kotary, Sharma, King, Vrabie, Fioretto, and Drgona]{kotary2026learning}
J.~Kotary, H.~Sharma, E.~King, D.~L. Vrabie, F.~Fioretto, and J.~Drgona, ``Learning to solve constrained bilevel control co-design problems,'' in \emph{Proc. 8th Annu. Learn. Dyn. Control Conf. (L4DC)}, ser. Proc. Mach. Learn. Res., vol. 331, 2026, pp. 222--241.

\bibitem[He et~al.(2026)He, Kaneko, Howell, Li, and Martins]{he2026adjoint}
S.~He, S.~Kaneko, M.~Howell, N.~Li, and J.~R. R.~A. Martins, ``Efficient adjoint-based design optimization with optimal control,'' \emph{arXiv preprint arXiv:2602.15242}, 2026.

\bibitem[Ramadan et~al.(2026)Ramadan, Dinenis, and Anitescu]{ramadan2026envelope}
M.~S. Ramadan, P.~Dinenis, and M.~Anitescu, ``Control and estimation co-design via envelope-theorem gradients,'' \emph{arXiv preprint arXiv:2609.36090}, 2026.

\bibitem[Fortenbacher et~al.(2018)Fortenbacher, Ulbig, and Andersson]{fortenbacher2018optimal}
P.~Fortenbacher, A.~Ulbig, and G.~Andersson, ``Optimal placement and sizing of distributed battery storage in low voltage grids using receding horizon control strategies,'' \emph{IEEE Trans. Power Syst.}, vol.~33, no.~3, pp. 2383--2394, 2018.

\bibitem[Hewing et~al.(2020)Hewing, Wabersich, Menner, and Zeilinger]{hewing2020learning}
L.~Hewing, K.~P. Wabersich, M.~Menner, and M.~N. Zeilinger, ``Learning-based model predictive control: Toward safe learning in control,'' \emph{Annu. Rev. Control Robot. Auton. Syst.}, vol.~3, pp. 269--296, 2020.

\bibitem[Fiacco(1983)]{fiacco1983introduction}
A.~V. Fiacco, \emph{Introduction to Sensitivity and Stability Analysis in Nonlinear Programming}.\hskip 1em plus 0.5em minus 0.4em\relax New York, NY, USA: Academic Press, 1983.

\bibitem[Andersson and Rawlings(2018)]{andersson2018sensitivity}
J.~A.~E. Andersson and J.~B. Rawlings, ``Sensitivity analysis for nonlinear programming in {CasADi},'' \emph{IFAC-PapersOnLine}, vol.~51, no.~20, pp. 331--336, 2018.

\bibitem[Frey et~al.(2026)Frey, Baumg{\"a}rtner, Frison, Reinhardt, Hoffmann, Fichtner, Gros, and Diehl]{frey2025differentiable}
J.~Frey \emph{et~al.}, ``Differentiable nonlinear model predictive control,'' in \emph{Proc. Adv. Neural Inf. Process. Syst.}, 2026, to be published.

\bibitem[Agrawal et~al.(2020)Agrawal, Barratt, Boyd, and Stellato]{agrawal2020learning}
A.~Agrawal, S.~Barratt, S.~Boyd, and B.~Stellato, ``Learning convex optimization control policies,'' in \emph{Proc. 2nd Conf. Learn. Dyn. Control (L4DC)}, ser. Proc. Mach. Learn. Res., vol. 120, 2020, pp. 361--373.

\bibitem[Zuliani et~al.(2025)Zuliani, Balta, and Lygeros]{zuliani2025bpmpc}
R.~Zuliani, E.~C. Balta, and J.~Lygeros, ``{BP-MPC}: Optimizing the closed-loop performance of {MPC} using {BackPropagation},'' \emph{IEEE Trans. Autom. Control}, vol.~70, no.~9, pp. 5690--5704, 2025.

\bibitem[Gros and Zanon(2020)]{gros2019data}
S.~Gros and M.~Zanon, ``Data-driven economic {NMPC} using reinforcement learning,'' \emph{IEEE Trans. Autom. Control}, vol.~65, no.~2, pp. 636--648, 2020.

\bibitem[Wills and Heath(2004)]{wills2004barrier}
A.~G. Wills and W.~P. Heath, ``Barrier function based model predictive control,'' \emph{Automatica}, vol.~40, no.~8, pp. 1415--1422, 2004.

\bibitem[Bertsekas(2019)]{bertsekas2019reinforcement}
D.~P. Bertsekas, \emph{Reinforcement Learning and Optimal Control}.\hskip 1em plus 0.5em minus 0.4em\relax Belmont, MA, USA: Athena Scientific, 2019.

\bibitem[Forsgren et~al.(2002)Forsgren, Gill, and Wright]{forsgren2002interior}
A.~Forsgren, P.~E. Gill, and M.~H. Wright, ``Interior methods for nonlinear optimization,'' \emph{SIAM Rev.}, vol.~44, no.~4, pp. 525--597, 2002.

\bibitem[W{\"a}chter and Biegler(2006)]{wachter2006implementation}
A.~W{\"a}chter and L.~T. Biegler, ``On the implementation of an interior-point filter line-search algorithm for large-scale nonlinear programming,'' \emph{Math. Program.}, vol. 106, no.~1, pp. 25--57, 2006.

\bibitem[Kerrigan and Maciejowski(2000)]{kerrigan2000soft}
E.~C. Kerrigan and J.~M. Maciejowski, ``Soft constraints and exact penalty functions in model predictive control,'' in \emph{Proc. UKACC Int. Conf. Control}, Cambridge, UK, 2000.

\bibitem[Zuliani et~al.(2026)Zuliani, Balta, and Lygeros]{zuliani2026policy}
R.~Zuliani, E.~C. Balta, and J.~Lygeros, ``Policy optimization with differentiable {MPC}: Convergence analysis under uncertainty,'' \emph{arXiv preprint arXiv:2601.01940}, 2026.

\bibitem[Bloom(1983)]{bloom1983solving}
J.~A. Bloom, ``Solving an electricity generating capacity expansion planning problem by generalized {Benders}' decomposition,'' \emph{Oper. Res.}, vol.~31, no.~1, pp. 84--100, 1983.

\bibitem[Anand et~al.(2024)Anand, Kordabad, Zanon, and Gros]{anand2024optimality}
A.~S. Anand, A.~B. Kordabad, M.~Zanon, and S.~Gros, ``Optimality conditions for model predictive control: Rethinking predictive model design,'' \emph{arXiv preprint arXiv:2412.18268}, 2024.

\bibitem[{Nord Pool}(2026)]{nordpool2026dayahead}
{Nord Pool}, ``Day-ahead prices,'' [Online]. Available: \url{https://data.nordpoolgroup.com/auction/day-ahead/prices}, 2026, {Accessed: Oct. 29, 2026}.

\bibitem[Zippenfenig(2024)]{zippenfenig2024openmeteo}
P.~Zippenfenig, ``{Open-Meteo.com Weather API},'' Zenodo, doi: 10.5281/zenodo.7970649, 2024.

\bibitem[Andersson et~al.(2019)Andersson, Gillis, Horn, Rawlings, and Diehl]{andersson2019casadi}
J.~A.~E. Andersson, J.~Gillis, G.~Horn, J.~B. Rawlings, and M.~Diehl, ``{CasADi}: a software framework for nonlinear optimization and optimal control,'' \emph{Math. Program. Comput.}, vol.~11, no.~1, pp. 1--36, 2019.

\bibitem[Hansen et~al.(2015)Hansen, Arnold, and Auger]{hansen2015evolution}
N.~Hansen, D.~V. Arnold, and A.~Auger, ``Evolution strategies,'' in \emph{Springer Handbook of Computational Intelligence}, J.~Kacprzyk and W.~Pedrycz, Eds.\hskip 1em plus 0.5em minus 0.4em\relax Berlin, Germany: Springer, 2015, pp. 871--898.

\bibitem[Akiba et~al.(2019)Akiba, Sano, Yanase, Ohta, and Koyama]{akiba2019optuna}
T.~Akiba, S.~Sano, T.~Yanase, T.~Ohta, and M.~Koyama, ``Optuna: A next-generation hyperparameter optimization framework,'' in \emph{Proc. 25th ACM SIGKDD Int. Conf. Knowl. Discovery Data Mining}, 2019, pp. 2623--2631.

\bibitem[Li and Milzarek(2022)]{li2022unified}
X.~Li and A.~Milzarek, ``A unified convergence theorem for stochastic optimization methods,'' in \emph{Proc. Adv. Neural Inf. Process. Syst.}, vol.~35, 2022, pp. 33\,107--33\,119.

\bibitem[Durrett(2019)]{durrett2019probability}
R.~Durrett, \emph{Probability: Theory and Examples}, 5th~ed.\hskip 1em plus 0.5em minus 0.4em\relax Cambridge, UK: Cambridge University Press, 2019.

\end{thebibliography}

\end{document}